\documentclass[a4paper,fleqn]{cas-sc}

\usepackage[numbers]{natbib}
\usepackage{siunitx}  
\usepackage{algorithm} 
\usepackage{algpseudocode} 
\usepackage{array} 
\usepackage{enumitem} 

\newcommand{\rt}[1]{\textsc{#1}}
\newcommand{\side}[1]{\textbf{#1}\par\vspace{2pt}\hrule\vspace{4pt}}
\newcommand{\sub}{\Statex \hspace{\algorithmicindent}\hspace{\algorithmicindent}--\ }
\newcommand{\tabeq}[1]{\refstepcounter{equation}(\theequation)\label{#1}}

\def\tsc#1{\csdef{#1}{\textsc{\lowercase{#1}}\xspace}}
\tsc{WGM}
\tsc{QE}
\tsc{EP}
\tsc{PMS}
\tsc{BEC}
\tsc{DE}

\begin{document}
\let\WriteBookmarks\relax
\def\floatpagepagefraction{1}
\def\textpagefraction{.001}
\shorttitle{Precision Where It Matters}
\shortauthors{K. Ruikar et~al.}

\title [mode = title]{Precision Where It Matters: Arithmetic and Spatial Mixed Precision for Faster, Energy-Efficient Turbulence Simulations on GPUs}

\author[1]{Kartik Ruikar}[orcid=0009-0009-5816-4490]
\cormark[1]
\ead{rkartik@alumni.iitm.ac.in}

\credit{---}

\affiliation[1]{organization={Indian Institute of Technology Madras, Department of Aerospace Engineering},
                city={Chennai},
                postcode={600036}, 
                country={India}}

\author[1]{CP AbdulGafoor}[orcid=0000-0002-2279-2788]

\credit{---}

\author[1]{Ritu Raj Kumar}[orcid=0009-0005-5347-4845]

\credit{---}

\author[1]{Raghuram BB}[orcid=0009-0008-4042-1631]

\credit{---}

\author[1]{Nagabhushana Rao Vadlamani}[orcid=0000-0002-8468-5216]
\cormark[1]
\ead{nrv@iitm.ac.in}

\credit{---}

\cortext[cor1]{Corresponding author}

\begin{abstract}
Modern GPUs execute reduced-precision (FP32) arithmetic at a far higher throughput than higher-precision (FP64). However, the growth and concentration of precision-related errors in the instantaneous solution remain unexplored. For a transitional NACA~0012 airfoil at $Re_c = 2\times10^5$ computed with an internal high-order finite-difference solver, FP32 misses the separation and reattachment and corrupts Reynolds stresses. The sub-precision error is traced to accumulation and cancellation in a few arithmetic stages and concentrates in the unsteady regions of the flow. On this basis, two mixed-precision strategies are proposed: Arithmetic Mixed Precision (AMP) and Spatial Mixed Precision (SMP). A kernel-level roofline analysis on six GPU architectures, from the V100 to the B200 encompassing four generations, shows that the gain depends jointly on the arithmetic intensity and on whether the kernels saturate the memory bandwidth. The filter and flux kernels are hence reformulated to take advantage of mixed precision. A framework is then proposed to estimate the mixed-precision gains for a given solver, problem, and GPU before implementation. For a supersonic turbulent boundary layer at Mach~1.3, both strategies reproduce the FP64 statistics and the estimator predicts the time per iteration within $8\%$ on all GPUs tested. Mixed precision reduces the runtime by $1.2-1.9$ times, the energy by $30\%-50\%$, and the cloud cost by $20\%-50\%$ depending on the GPU architecture. Workstation GPUs thus reach about $75\%$ of the throughput of server-grade GPUs in FP64, at about half the energy and a third of the cost.
\end{abstract}

%




\maketitle

\suppressfloats[t]   
\begin{table}[t]     
\fbox{%
\begin{minipage}{\dimexpr\linewidth-2\fboxsep-2\fboxrule\relax}
\small
\textbf{Nomenclature}\par\vspace{4pt}
\begin{minipage}[t]{0.49\linewidth}
\begin{tabular}{@{}>{\raggedright\arraybackslash}p{0.24\linewidth}
                   >{\raggedright\arraybackslash}p{\dimexpr0.76\linewidth-2\tabcolsep\relax}@{}}
$Re_c$ & Reynolds number based on the airfoil chord \\
$Re_\theta$ & Reynolds number based on $\theta_{\mathrm{in}}$ \\
$\theta_{\mathrm{in}}$ & Inlet boundary layer momentum thickness \\
$\alpha_f$ & Coefficient of the implicit filter \\
$\omega$ & Local frequency, strain rate magnitude \\
$m$, $e$ & Number of mantissa and exponent bits \\
$\epsilon$ & Machine epsilon \\
$\epsilon_u$ & Error in $u$ between FP32 and FP64 \\
$I$ & Arithmetic intensity, FLOP per byte \\
$\beta$ & Fraction of kernel time on data movement \\
\end{tabular}
\end{minipage}\hfill
\begin{minipage}[t]{0.49\linewidth}
\begin{tabular}{@{}>{\raggedright\arraybackslash}p{0.24\linewidth}
                   >{\raggedright\arraybackslash}p{\dimexpr0.76\linewidth-2\tabcolsep\relax}@{}}
$F_r$, $D_r$, $t_r$ & FLOP, DRAM bytes, and time per launch of kernel $r$ \\
$B$ & Peak DRAM bandwidth \\
$P_{64}$, $P_{32}$ & Peak FP64 and FP32 throughput \\
$N_{\mathrm{SM}}$ & Number of streaming multiprocessors \\
$f_{\mathrm{clk}}$ & Clock frequency \\
$n_{\mathrm{cvt}}$ & FP32/FP64 conversions per cycle per SM \\
$n_{\mathrm{thr}}$ & Maximum resident threads per SM \\
$\eta$ & Achievable fraction of $B$ \\
$\rho_{r,s}$ & Traffic ratio of kernel $r$ under strategy $s$ \\
$\sigma_p$ & Work fraction of the FP$p$ block in SMP \\
\end{tabular}
\end{minipage}
\end{minipage}}
\end{table}

\section{Introduction}\label{sec:intro}

\begin{figure}
    \centering
    \includegraphics[width=0.9\linewidth]{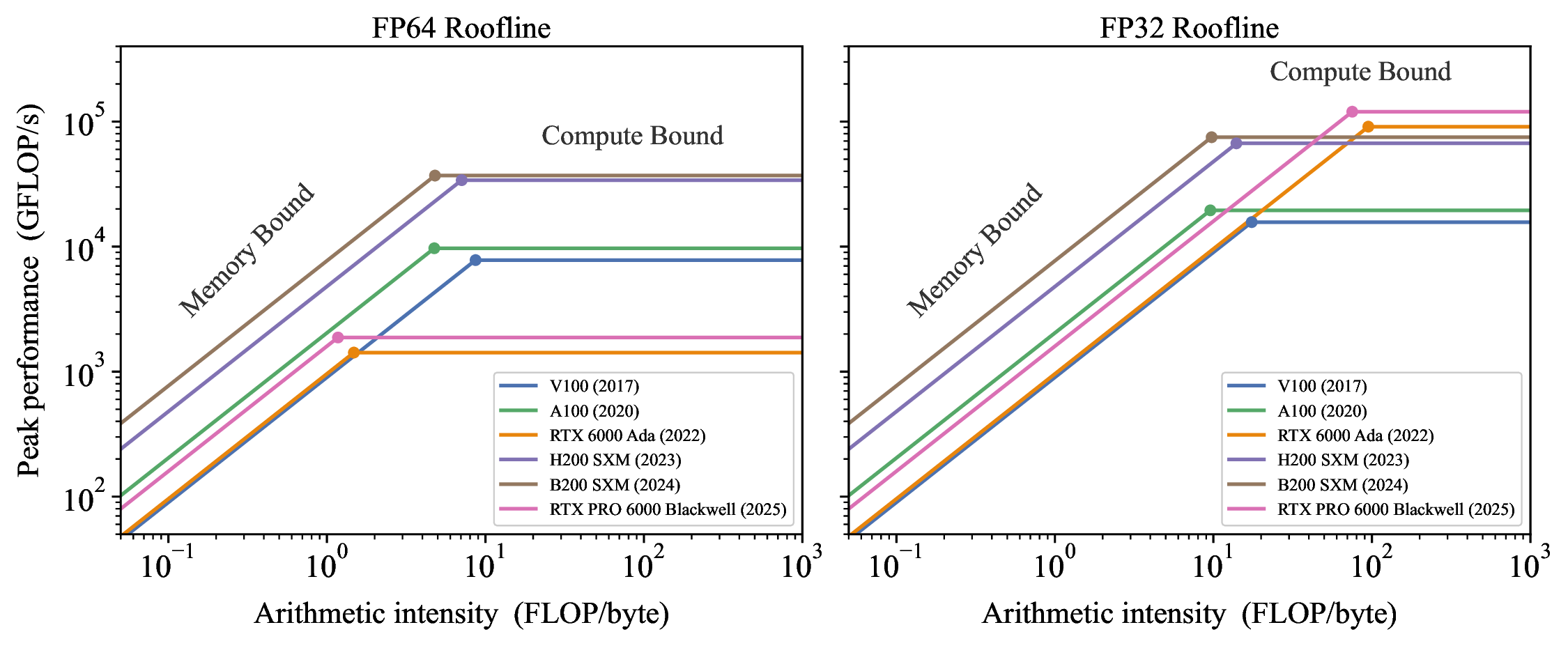}
    \caption{Roofline models of GPU architectures released between 2017 and 2026, for (left) FP64 and (right) FP32 arithmetic. The peak attainable performance (GFLOP/s) is shown as a function of the arithmetic intensity $I$ (FLOP/byte). The markers indicate the ridge point of each roofline, below which the performance is limited by the memory bandwidth, and above which it is limited by the peak arithmetic throughput.}
    \label{fig:roofline-plot}
\end{figure}

Scale-resolving simulations of turbulence have evolved into an essential tool for modern engineering and scientific analysis. Driven by advances in numerical methods and computing hardware, these simulations are now routinely applied to configurations of increasing complexity, from aerodynamic surfaces and turbomachinery passages to atmospheric boundary layers ~\citep{Brandvik2010An, van2017microhh, goc2021large}. Until relatively recently, these simulations have almost invariably been computed using IEEE FP64 floating-point arithmetic (FP64). As noted by \citet{dongarra2024hardware}, modern computing architectures, particularly GPU accelerators, offer specialised hardware for reduced precision arithmetic that can significantly accelerate the time to solution. On these accelerators, the lower-precision computations provide higher performance and power efficiency. This acceleration arises from two sources. A lower precision value occupies fewer bytes, so that less data is moved through the memory hierarchy. More lower-precision operations can be issued per cycle, so that the arithmetic throughput is higher. Following \citet{williams2009roofline} roofline analysis, the dominating effect depends on where a given problem falls on the roofline of the target architecture. If its performance is bound by the memory bandwidth, the gain comes mainly from the reduced data movement, whereas if it is bound by the peak arithmetic throughput, the gain comes mainly from the higher throughput. Most CFD solvers have a low arithmetic intensity due to large, relatively sparse linear algebra systems and are therefore memory bandwidth bound. Fig.~\ref{fig:roofline-plot} presents the roofline for the GPU architectures considered in this study. It shows the attainable performance (FLOP/s) as a function of the arithmetic intensity $I$ (FLOP/byte) of the problem, for both double and FP32 computation. The point at which the sloped and flat parts of each roofline meet is termed the ridge point. Below the arithmetic intensity of this point, the performance is limited by the memory bandwidth, and above it, by the peak arithmetic throughput. Reducing the precision from FP64 to FP32 increases the arithmetic intensity by close to a factor of two ~\citep{williams2009roofline}. For a problem lying within the memory-bound, sloped region of the roofline, this increase in arithmetic intensity translates directly into a comparable increase in the attainable peak performance. For example, the workstation architectures RTX6000 Ada and RTX PRO 6000 saturate quickly under FP64, given their lower FP64 throughput. Their FP64 peak is around $25$ and $20$ times lower than that of the H200 and the B200, respectively. However, for FP32, their peak throughput becomes comparable to, or even exceeds, that of considerably more expensive server-grade architectures.

\begin{figure}[pos=!htbp]
    \centering
    \includegraphics[width=0.9\linewidth]{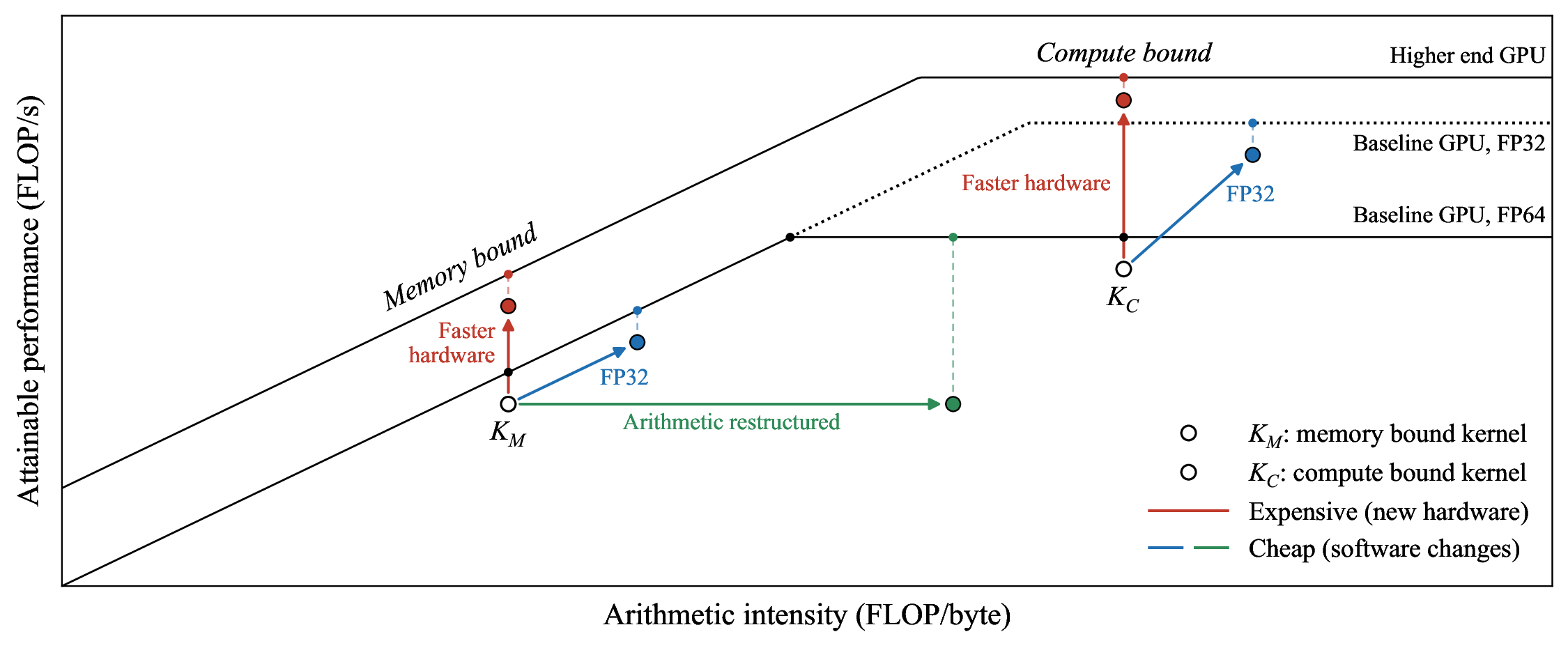}
    \caption{Schematic of the routes to increase the attainable performance of a memory-bound kernel, $K_M$, and a compute-bound kernel, $K_C$. The solid lines denote the FP64 rooflines of a baseline and a higher-end GPU, and the dotted line the FP32 roofline of the baseline GPU. The small markers indicate the ceiling attainable at each new position.}
    \label{fig:roofline-strategies}
\end{figure}

The roofline also suggests how the performance of a given kernel may be increased, and where reduced precision fits among the available options. Fig.~\ref{fig:roofline-strategies} illustrates this schematically for two kernels, a memory-bound kernel, $K_M$, and a compute-bound kernel, $K_C$, on a baseline GPU. The small markers on the rooflines indicate the ceiling that each kernel can attain at its position. The most direct route is to move to a higher-end architecture, which raises the roofline itself without any change to the solver. For $K_M$ (route 1), the higher memory bandwidth raises the sloped part of the roofline, and for $K_C$ (route 4), the higher arithmetic throughput raises its flat part. This route, however, comes at a substantially higher cost in hardware, rental, and energy. The remaining routes require only changes to the software, and are therefore considerably cheaper. Reducing the precision from FP64 to FP32 benefits both kernels. For $K_M$ (route 2), halving the number of bytes per value doubles the arithmetic intensity, and moves the kernel up the sloped part of the roofline. For $K_C$ (route 5), the arithmetic is in addition executed at the higher FP32 throughput, so that the kernel moves toward the FP32 ceiling. Alternatively, the arithmetic of $K_M$ may be restructured, for instance by recasting an operation as a dense matrix product (route 3). This raises the arithmetic intensity at a similar runtime, and moves the kernel into the compute-bound region, where its ceiling is set by the arithmetic throughput rather than by the memory bandwidth. Such a restructuring typically increases the number of operations performed, and pays off only where the architecture offers a high throughput in the precision in which the arithmetic is executed. All five routes are examined in the present work.

This opportunity has motivated a growing body of work across several disciplines. In weather and climate modelling, \citet{https://doi.org/10.1029/2020MS002246} have demonstrated that lower precision and less exact computing open up large performance improvements. \citet{hatfield_accelerating_2019} targeted the Legendre transforms, among the most expensive components of the Integrated Forecasting System (IFS) weather model, for execution on the NVIDIA FP16 tensor cores. They found that most of the transform could be computed in half precision without significant loss of forecast skill. \citet{haridas2022deep} employed deep neural networks to correct the sub-precision errors in simulating fluid dynamic problems, demonstrating the efficacy of a tightly coupled ML-CFD hybrid solver on a Kolmogorov forced turbulence test case. Recently, \citet{siklosi2025reduced} examined reduced and mixed precision for explicit finite difference schemes applied to turbulent flows, demonstrating measurable speedup and memory savings for the Taylor--Green vortex using the OpenSBLI framework. 

These opportunities raise a central question, namely, to what extent lower precision formats can be exploited in scale-resolving simulations of turbulence without a loss of accuracy. As early as \citet{homann2007impact}, no statistical difference was found between single and FP64 in pseudo-spectral DNS of isotropic turbulence. The energy spectrum changed only after a substantial truncation of the mantissa. More recently, \citet{karp2025effects} examined two incompressible solvers, Neko and Simson, and two compressible solvers, PadeLibs and SSDC, on configurations including turbulent channel flow, forced transition in a channel, and the flow past a cylinder. They found the flow statistics to be largely robust to a reduction in precision, with FP32 generally usable throughout the simulation. \citet{brogi2024floating} observed that FP32 is adequate for laminar cases in OpenFOAM but unstable for decaying turbulence, a starting jet, and a volcanic plume. Similarly, for the high-order ADER-DG method, \citet{marot2025mixed} found that FP32 retains the formal order of accuracy only up to a moderate order. Most of this existing evidence establishes that the mean and time-averaged flow statistics are robust to a reduction in precision. However, comparatively little is known about the sub-precision error that underlies them. This raises a set of questions that the present study seeks to explore:
\begin{itemize}
    \item How does the sub-precision error develop and accumulate in the instantaneous solution over long integration times?
    \item Can the underlying mechanisms be exploited to devise mixed precision strategies that go beyond a uniform reduction in precision, while preserving both the flow statistics and the flow physics?
    \item Can the gains of mixed precision for a given combination of solver, problem, and accelerator be estimated by a practitioner, before the strategy is implemented?
\end{itemize}

To that end, the present study makes use of the in-house, high-order, GPU-accelerated solver COMPSQUARE. The characteristics of the sub-precision error are first examined on the Taylor-Green vortex and on the transitional flow around a NACA 0012 airfoil. The error is tracked in the instantaneous solution, and its sensitivity is examined both for the arithmetic of the solver and across the regions of the domain. Based on these findings, novel mixed precision strategies are proposed. Their accuracy and computational performance are assessed across six GPU architectures: V100, RTX 6000 Ada, RTX PRO 6000, A100, H200, and B200. Neither strategy relies on features specific to the solver, and can therefore be implemented in other structured solvers. To understand where the gains of these strategies originate, a roofline analysis is performed at the per-kernel level. This analysis identified the kernels whose formulation limited the benefit of the strategies. Two alternative formulations are therefore explored, one for the implicit filter and one for the flux construction. A framework is then developed to estimate the gains of the strategies before they are implemented. Finally, the complete framework is tested independently on a supersonic turbulent boundary layer. The estimated gains agree closely with the measured ones on all the architectures tested, and the mixed precision strategies deliver substantial gains in runtime and energy without a loss of accuracy.

The paper is organised as follows. Section~\ref{sec:characteristics} introduces the floating-point formats, the in-house solver COMPSQUARE, and the two test cases (the Taylor-Green vortex and the flow around a NACA 0012 airfoil). It then examines how the sub-precision error evolves in the instantaneous solution. Section~\ref{sec:Strategies} presents the mixed-precision strategies: arithmetic mixed precision (AMP) and spatial mixed precision (SMP). The same section introduces the GEMM filtering (GF) and total flux (TF) formulations of the filter and flux kernels. Section~\ref{sec:roofline-estimator} performs a kernel-level roofline analysis on six GPU architectures considered in this study, and develops a framework to estimate the gains of the strategies before they are implemented. Section~\ref{sec:results} assesses the accuracy of AMP and SMP on the NACA 0012 case. It then assesses their accuracy, their computational gains, and the estimator on an entirely new configuration, a supersonic turbulent boundary layer. The limitations of the present study are discussed in Section~\ref{sec:limitations}, and concluding remarks are presented in Section~\ref{sec:conclusion}.

\section{Characteristics of sub-precision errors}\label{sec:characteristics}
In the present study, attention is focused on the role of floating-point precision and its impact on the physics of turbulence. This section describes how real numbers are represented in the floating-point formats considered, and the mechanisms through which reduced precision can degrade a computation. Subsequently, the in-house solver employed in this work is discussed and used to examine the sub-precision error on two test cases that include the Taylor-Green vortex and the flow around a NACA 0012 airfoil.

\subsection{floating-point numbers}\label{sec:floating-point-error}

\begin{table}[width=.9\linewidth,cols=4,pos=h]
\caption{Floating-point formats}
\label{table:floating-point-formats}
\begin{tabular*}{\tblwidth}{@{} LLLLL@{} }
\toprule
Precision & bits & m & e & $\epsilon$ \\
\midrule
FP64     & 64 & 52 & 11 & $2^{-53} \approx 2 \cdot 10^{-16}$ \\
FP32     & 32 & 23 & 8  & $2^{-24} \approx 6 \cdot 10^{-8}$  \\
FP16     & 16 & 10 & 5  & $2^{-11} \approx 5 \cdot 10^{-4}$  \\
bfloat16 & 16 & 7  & 8  & $2^{-8} \approx 4 \cdot 10^{-3}$   \\
E4M3     & 8  & 3  & 4  & $2^{-4} = 0.0625$                  \\
E5M2     & 8  & 2  & 5  & $2^{-3} = 0.125$                   \\
\bottomrule
\end{tabular*}
\end{table}

A floating-point number is represented in a finite number of bits, partitioned into a sign, an exponent, and a mantissa (or significand). The different floating-point formats, ranging from 8 to 64 bits, are summarised in Table~\ref{table:floating-point-formats}. Following the IEEE~754 standard, if $s$ is the sign bit, $m$ the number of mantissa bits and $e$ the number of exponent bits, then the value of a normalised floating-point number $N$ is given by:

\begin{equation}
     N = (-1)^{s} \times \left(1 + \sum_{i=1}^{m} b_{i} 2^{-i}\right) \times 2^{(E - \text{B})}
    \label{eq:floating-point-value}
\end{equation}

where $b_{i} \in \{0,1\}$ are the mantissa bits, $E$ is the unsigned integer encoded in the $e$ exponent bits, and the exponent bias $B$ is $2^{e-1} - 1$. The sign bit determines the sign of the floating-point number. The exponent determines the dynamic range of representable values, while the mantissa dictates the precision with which a given value is stored. Since the mantissa is allotted only a finite number of bits, a real number is in general not represented exactly but is rounded to the nearest representable value. This rounding introduces a relative error, bounded by the machine epsilon ($\epsilon$) of the format given by $2^{-(m+1)}$. 

\begin{table}[width=\linewidth,cols=3,pos=!htbp]
\caption{Mechanisms through which reduced precision degrades a computation, each illustrated with a simple example evaluated in FP32.}
\label{table:error-mechanisms}
\small
\begin{tabular*}{\tblwidth}{@{} >{\raggedright\arraybackslash}m{0.14\linewidth}
                               >{\raggedright\arraybackslash}m{0.48\linewidth}
                               >{\raggedright\arraybackslash}m{0.32\linewidth} @{}}
\toprule
Mechanism & Example & Occurrence in a CFD solver \\
\midrule
Accumulation &
$10^{4} + \displaystyle\sum_{n=1}^{10^{6}} 10^{-4} \xrightarrow{\ \mathrm{FP32}\ } 10^{4}$ (exact $10100$) &
Time integration of the conservative variables, running sums of statistics \\
\midrule
Overflow &
$(10^{20})^2 \xrightarrow{\ \mathrm{FP32}\ } \infty$ (exact $10^{40}$) \newline
FP32 maximum: $\approx 3.4 \times 10^{38}$ &
Products of large quantities, such as squared norms of unscaled dimensional fields \\
\midrule
Underflow &
$(10^{-23})^2 \xrightarrow{\ \mathrm{FP32}\ } 0$ (exact $10^{-46}$) \newline
FP32 minimum: $\approx 1.2 \times 10^{-38}$ &
Products of small quantities, such as residuals and near-wall gradients \\
\midrule
Cancellation &
$1.0000001 - 1 \xrightarrow{\ \mathrm{FP32}\ } 1.19 \times 10^{-7}$ (exact $10^{-7}$) &
Recovery of pressure from the total energy, finite difference stencils, grid metrics \\
\bottomrule
\end{tabular*}
\end{table}

The finite length of the mantissa and of the exponent gives rise to the mechanisms summarised in Table~\ref{table:error-mechanisms}, through which a reduced precision can degrade a computation. The first is accumulation. Every arithmetic operation is rounded, with a relative error bounded by $\epsilon$. When the operands are of comparable magnitude, this error remains small. However, issues arise when an operation is performed between two numbers $x$ and $y$ of widely differing magnitude, i.e., $x \lll y$. In such cases, if $x < \epsilon y$, the smaller quantity is effectively lost in the representation of the sum. This is frequently encountered in long-running summations, in which a small update is repeatedly added to a much larger total. As analysed by \citet{higham1993accuracy}, the successive updates are then progressively lost, and the rounding error accumulates over the summation. Other mechanisms are overflow and underflow. A value whose magnitude exceeds the largest representable number of the format overflows to infinity. A value smaller than the smallest representable number loses its precision, or is flushed to zero. These are commonly avoided by rescaling the variables into the representable range of the format, or by clipping the values that exceed it \citep{https://doi.org/10.1029/2020MS002246, higham2019squeezing}. Lastly, cancellation arises from the subtraction of two nearly equal quantities, each already carrying a sub-precision error. Following \citet{goldberg1991every}, the leading digits then cancel, and the error is left to dominate the small difference that remains. As shown by \citet{benz2012dynamic}, such cancellation can destroy the accuracy of a scientific computation entirely, without any outward sign of failure. In a time marching scheme, a cancellation error introduced at one instant can be amplified again at every subsequent stage. In the present study, only FP64 and FP32 are considered, owing to their established use in scientific and CFD computations. Overflow and underflow are avoided at these precision levels by the non-dimensional formulation of the solver and the wide exponent range of FP32. Accumulation and cancellation, in contrast, arise from the finite mantissa and the relative rounding error it incurs in every arithmetic operation. They constitute the source of the sub-precision errors examined in the present work.

Accumulation is of particular concern for the time-averaged statistics, which are accumulated as a running sum, $S$, over a large number of samples. As the number of samples grows, $S$ becomes much larger than each new sample, $x_n$. Once $x_n < \epsilon S$, the low-order digits of each new sample are lost in the addition, and the running mean ceases to converge. In full FP32, the statistics are therefore accumulated using the compensated summation of \citet{kahan1965pracniques}, given in Eq.~\eqref{eq:kahan}.

\begin{equation}
    y = x_n - c, \quad t = S + y, \quad c = (t - S) - y, \quad S = t.
    \label{eq:kahan}
\end{equation}

\noindent Here, $c$ is a compensation term that holds the part of the previous sample lost in rounding, and is initialised to zero. At each step, the new sample is first corrected by this lost part, giving $y$. The corrected sample is then added to the running sum, giving $t$, and the low-order digits of $y$ are again lost in this addition. The difference $t - S$ recovers the part of $y$ that was actually added to the sum, so that subtracting $y$ from it yields the part that was lost, with its sign reversed. This is stored in $c$ and restored to the sum at the next step, and the running sum is finally updated to $t$. The rounding error of the accumulated sum thereby remains bounded, independent of the number of samples.

\subsection{Numerical method and test cases}\label{sec:COMPSQUARE}
The computations in the present work are carried out using the in-house solver COMPSQUARE ~\citep{vadlamani2018distributed,abdulgafoor2024entropy,clausen2013entropically}, written in FORTRAN and parallelised for GPU architectures using OpenACC directives. A full FP32 executable is obtained by compiling the solver with the default four-byte reals. The baseline full FP64 executable, by contrast, is obtained by promoting the reals to eight bytes through the \texttt{-r8} flag of the \texttt{nvfortran}/\texttt{pgf90} compiler. The solver is equipped with both high-order explicit and compact schemes (up to $6^{th}$ order) for spatial discretisations and fourth-order explicit Runge-Kutta for temporal integration, in line with the schemes proposed by ~\citet{visbal2002use}. The solver is parallelised to scale across multiple Central Processing Units (CPUs) using the Message Passing Interface (MPI) and across multiple Graphics Processing Units (GPUs) using OpenACC. A high-order Padé-type implicit spatial filter of up to $10^{th}$ order accuracy with an adjustable coefficient ($ - 0.5 < \alpha_f < 0.5$) is used to suppress any high-frequency numerical instabilities arising due to unresolved wave numbers. The superior results of the implicit filter over its explicit counterparts, or sub-grid scale (SGS) models, are discussed by \citet{visbal1999high}. The implicit filter, owing to its tri-diagonal formulation, introduces an inherent data dependency between successive grid points. The resulting linear system is conventionally solved using the Thomas algorithm, and this remains the default approach adopted in the present study. Furthermore, velocities are normalised using $u_\infty$, while density, pressure, and temperature are normalised by $\rho_\infty$, $\rho_\infty u_\infty^2$, and $T_{\infty}$, respectively. The characteristics of sub-precision error are now examined using the solver on two configurations of contrasting character, each simulated in both double and FP32.

    \subsubsection{Taylor-Green Vortex}\label{sec:TGV}
    Attention is first turned to the Taylor-Green vortex, a canonical case of freely decaying, homogeneous turbulence. It is simulated at a Reynolds number of $Re = 1600$ and a Mach number of $0.1$, in a triply periodic cubic domain of side $\pi L$, where $L$ is the reference length, following \citet{giangaspero2015case}. The domain is discretised on a uniform $256^3$ grid, and the computation is advanced with a non-dimensional time step of $10^{-3}$ on a single V100 GPU. The initial flow field is prescribed as:
        \begin{equation}
            \begin{aligned}
                u &= V_0 \sin\!\left(\tfrac{x}{L}\right)\cos\!\left(\tfrac{y}{L}\right)\cos\!\left(\tfrac{z}{L}\right) \\
                v &= -V_0 \cos\!\left(\tfrac{x}{L}\right)\sin\!\left(\tfrac{y}{L}\right)\cos\!\left(\tfrac{z}{L}\right) \\
                w &= 0 \\
                p &= p_0 + \frac{\rho_0 V_0^2}{16}\left(\cos\!\left(\tfrac{2x}{L}\right) + \cos\!\left(\tfrac{2y}{L}\right)\right)\left(\cos\!\left(\tfrac{2z}{L}\right) + 2\right) \\
                \rho &= \frac{p}{R T_0}
            \end{aligned}
            \label{eq:tgv_init}
        \end{equation}

\begin{figure}
        \centering
        \includegraphics[width=0.8\linewidth]{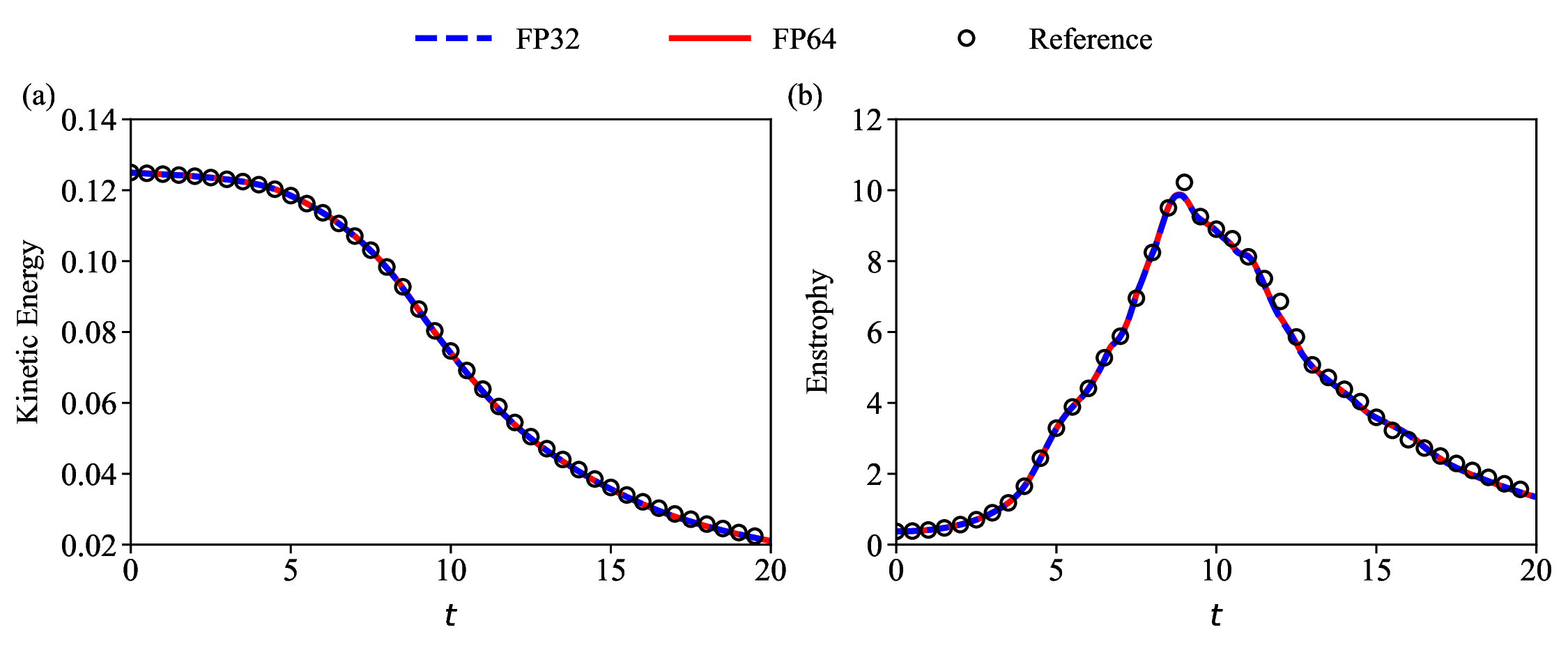}
        \caption{Comparison of (a) turbulent kinetic energy and (b) enstrophy for the Taylor-Green vortex at $Re = 1600$. Results are shown for FP64, FP32 and the reference data of \citet{giangaspero2015case}.}
        \label{fig:tgv-validation}
    \end{figure}

    The temporal evolution of the enstrophy and the volume-averaged kinetic energy obtained in FP32 is compared with the FP64 computation and the reference data in Fig.~\ref{fig:tgv-validation}. Both the FP64 and FP32 predictions capture the evolution of the flow, namely the growth of enstrophy through vortex stretching, the attainment of a peak at around $t \approx 10$ marking the transition to fully developed turbulence, and the subsequent viscous decay. The kinetic energy is in agreement with the reference data throughout. A similar observation was made by \citet{siklosi2025reduced}, who found that FP32 reproduced the evolution of the Taylor-Green vortex. This is also consistent with the earlier pseudo-spectral simulations of isotropic turbulence by \citet{homann2007impact}, in which no statistical difference was found between FP32 and FP64. Hence, in the absence of solid boundaries, the decay of turbulence in the Taylor-Green vortex is found to be insensitive to the reduction from FP64 to FP32. However, this insensitivity does not persist once solid boundaries are introduced.
    
    \subsubsection{Flow around a NACA 0012 wing section}\label{sec:NACA}
    \begin{figure}
        \centering
        \includegraphics[width=0.9\linewidth]{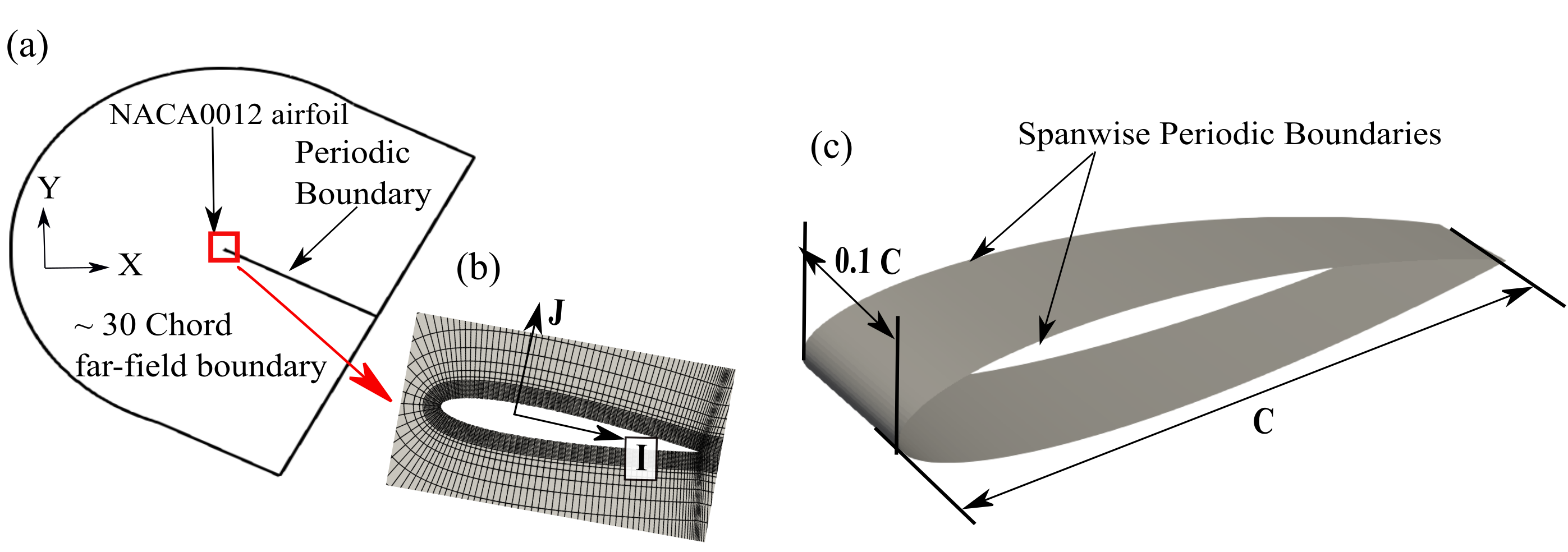}
        \caption{Computational setup for the flow around the NACA 0012 airfoil. (a) The C-type domain, with the far-field boundary placed at around $30C$ from the airfoil and the wake cut treated as a periodic boundary. (b) Magnified view of the structured mesh near the airfoil, showing every third grid point, with $I$ along the airfoil surface and $J$ in the wall-normal direction. (c) The spanwise extent of $0.1C$, bounded by periodic boundaries.}
        \label{fig:airfoil-layout}
    \end{figure}
    
    A considerably more stringent test is provided by the flow around a NACA 0012 airfoil, a wall-bounded configuration in which the near-wall gradients and the developing boundary layer are sensitive to small perturbations. Fig.~\ref{fig:airfoil-layout} shows the C-type computational domain and the boundary conditions employed for the simulation. The flow is simulated at a chord-based Reynolds number of $Re_c = 2 \times 10^5$ and a free-stream Mach number of $M_\infty = 0.1$, at which the compressibility effects are negligible. The mesh is comprised of $1113 \times 244 \times 64$ grid points in the $N_I \times N_J \times N_K$ directions, where $I$ is along the airfoil surface, $J$ is in the wall-normal direction, and $K$ is in the spanwise direction. As shown in Fig.~\ref{fig:airfoil-layout}(a), the far-field boundary is placed at around $30C$ from the airfoil, and the wake cut is treated as a periodic boundary. Of the 1113 points along $I$, 784 are distributed on the airfoil surface. A magnified view of the structured, orthogonal mesh near the airfoil is shown in Fig.~\ref{fig:airfoil-layout}(b), with every third grid point displayed. Fig.~\ref{fig:airfoil-layout}(c) shows the spanwise extent of $0.1C$, with periodic boundary conditions applied on either side. This extent is large enough to accommodate the dominant instability modes during the breakdown of the leading edge shear layer \citep{visbal2018analysis}. A non-dimensional time step, $\Delta t\, U_\infty / C$, of $8 \times 10^{-6}$ is used for the time integration. An isothermal no-slip condition, $u = u_b$ and $T = T_b$, is imposed on the airfoil surface. Here $u_b$ is the velocity of the airfoil surface, and $T_b$ is the wall temperature, which is set to the stagnation temperature of the free stream. Since the airfoil is held stationary at an angle of attack of $4^\circ$, $u_b$ is set to zero.

    \begin{figure}
        \centering
        \includegraphics[width=0.9\linewidth]{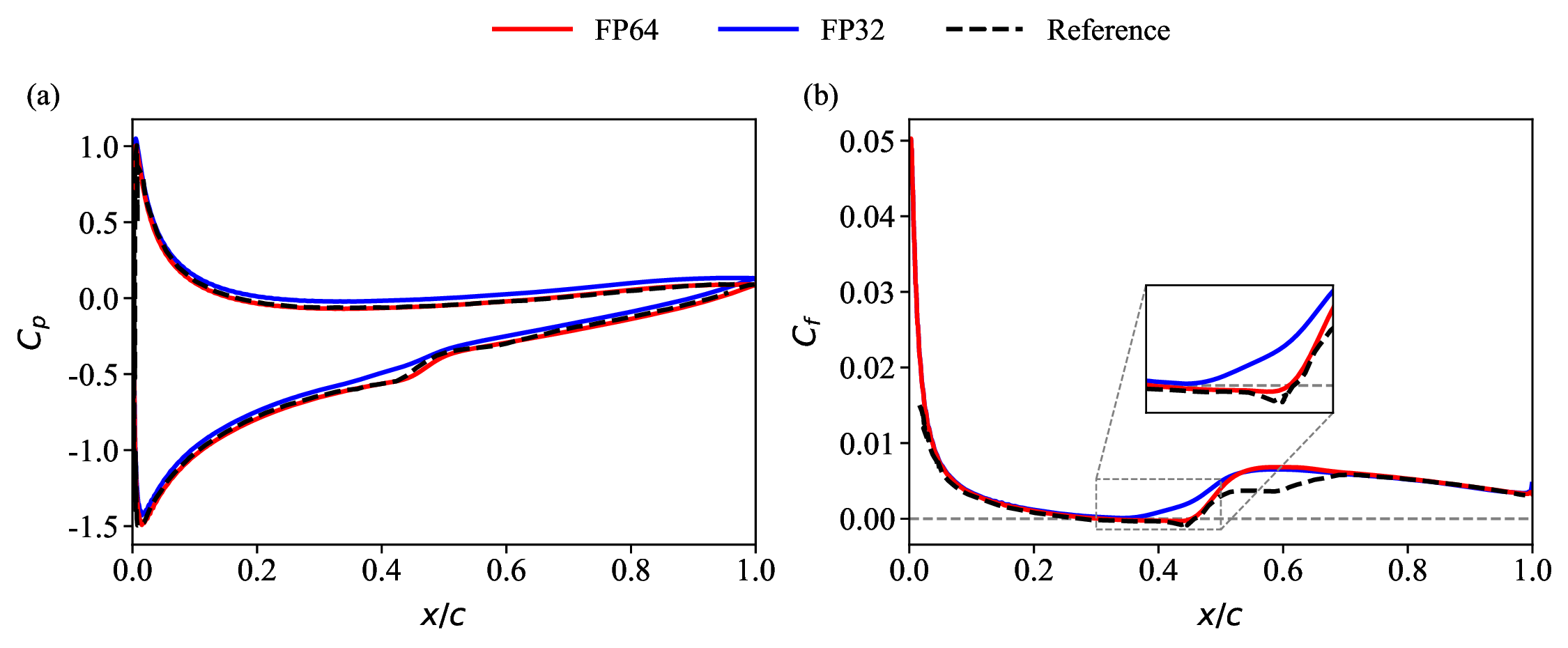}
        \caption{Comparison of the time-averaged and span-averaged (a) pressure coefficient, $C_p$, and (b) skin friction coefficient, $C_f$, along the airfoil surface for the NACA 0012 configuration. Results are shown for FP64 and FP32, together with the reference LES of \citet{visbal2018analysis} (black diamonds).}
        \label{fig:Cp-Cf-FP32-FP64}
    \end{figure}

    The simulation is first advanced in FP64 for about 10 convective time units, $tU_\infty/C$, by which point the Kelvin-Helmholtz instability has emerged in the flow. The terminal state of this run is subsequently adopted as the initial condition for the full FP32 computation, so that the error accumulation is examined on an established, physically representative flow field. The computation is first advanced for about 2 convective time units to flush out the initial transient. Then it is further advanced for 4 convective time units, over which the mean statistics are accumulated until the peak of the mean $C_p$ ceases to change. The pressure coefficient, $C_p$, and the skin friction coefficient, $C_f$, are defined in Eq.~\eqref{eq:Cp-Cf},

    \begin{equation}
        \begin{aligned}
            C_p &= \frac{p - p_\infty}{\tfrac{1}{2}\rho_\infty U_\infty^2}, \\[4pt]
            C_f &= \frac{\tau_w}{\tfrac{1}{2}\rho_\infty U_\infty^2}, \qquad \tau_w = \mu_w \left.\frac{\partial u_t}{\partial n}\right|_{w},
        \end{aligned}
        \label{eq:Cp-Cf}
    \end{equation}
    
    \noindent where $p_\infty$, $\rho_\infty$, and $U_\infty$ are the free stream pressure, density, and velocity, $\tau_w$ is the wall shear stress, $\mu_w$ is the dynamic viscosity at the wall, $u_t$ is the velocity component tangential to the airfoil surface, and $n$ is the wall normal coordinate. The resulting time-averaged and span-averaged distributions of $C_p$ and $C_f$ along the airfoil surface are compared with the reference LES of \citet{visbal2018analysis} in Fig.~\ref{fig:Cp-Cf-FP32-FP64}.

    \begin{figure}
        \centering
        \includegraphics[width=0.9\linewidth]{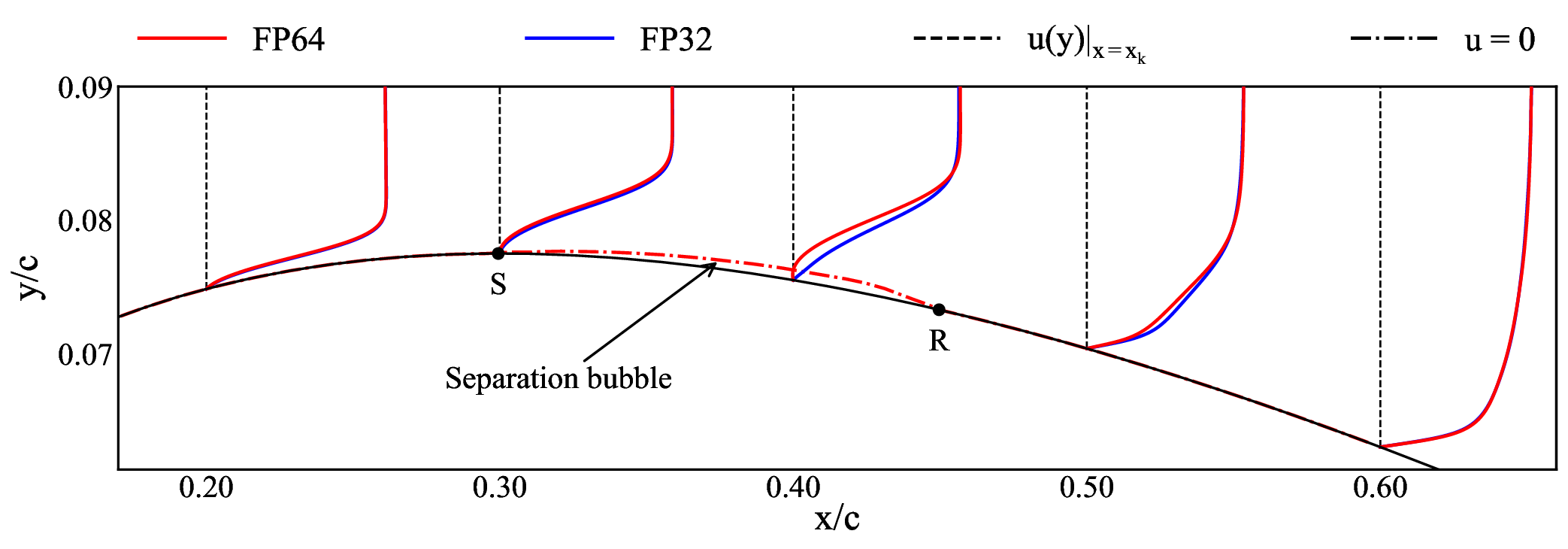}
        \caption{Mean streamwise velocity profiles over the suction surface of the NACA~0012 airfoil at $x/c = 0.2$-$0.6$ stations. The dash-dotted $u = 0$ iso-line bounds the FP64 separation bubble between the separation (S) and reattachment (R) points. The FP32 profiles show no reversed flow at $x/c = 0.4$ and $0.5$, and hence miss both points.}
        \label{fig:Separation_FP64_FP32}
    \end{figure}
    
    The FP32 distribution of the mean pressure coefficient departs slightly from the FP64 distribution, mostly around $x/c \approx 0.3$ to $0.4$. This departure is considerably more pronounced in the skin friction coefficient. While the FP32 and FP64 predictions coincide over the forward portion of the airfoil, a noticeable deviation emerges in the region of the separated and reattaching shear layer. This deviation is attributed to the sub-precision error accumulated in this region, where the small-scale, high-frequency motions of the separated and reattaching boundary layer are most active. Fig.~\ref{fig:Separation_FP64_FP32} shows the separation bubble, identified from the region of reversed streamwise velocity. The FP64 computation predicts reversed flow at the stations $x/c = 0.4$ and $0.5$, whereas the FP32 computation predicts none. The separation and the subsequent reattachment are therefore missed entirely in FP32, consistent with the $C_f$ distribution. Downstream of reattachment, both computations depart to some extent from the reference LES. Since this discrepancy is common to FP64 and FP32, it is not attributed to the arithmetic precision. Hence, unlike the freely decaying turbulence in the absence of solid boundaries, the present case of natural separation and reattachment is found to be sensitive to the reduction from FP64 to FP32.

\subsection{Evolution of the sub-precision error}\label{sec:error-evolution}
To characterise how the sub-precision error develops, the FP32 computation of the flow around the NACA 0012 airfoil is further advanced for 35 convective time units. The FP64 computation serves as the reference against which the FP32 results are assessed, owing to the extensive prior validation of the solver in FP64. The cumulative error in the instantaneous dominant velocity component, $u$, is quantified through its normalized $L_2$ norm, defined as:

\begin{equation}
    \|\epsilon_u\|_2 = \sqrt{ \frac{1}{N_I N_J N_K}
    \sum_{i=1}^{N_I} \sum_{j=1}^{N_J} \sum_{k=1}^{N_K} 
    \left(u_{ijk} - u'_{ijk}\right)^2 },
    \label{eq:epsilon_u}
\end{equation}

\noindent where $u$ and $u'$ denote the velocity from the FP64 and the FP32 computations, respectively, and $N_I$, $N_J$, and $N_K$ are the number of grid points in the $x$, $y$, and $z$ directions.

\begin{figure}
    \centering
    \includegraphics[width=0.6\linewidth]{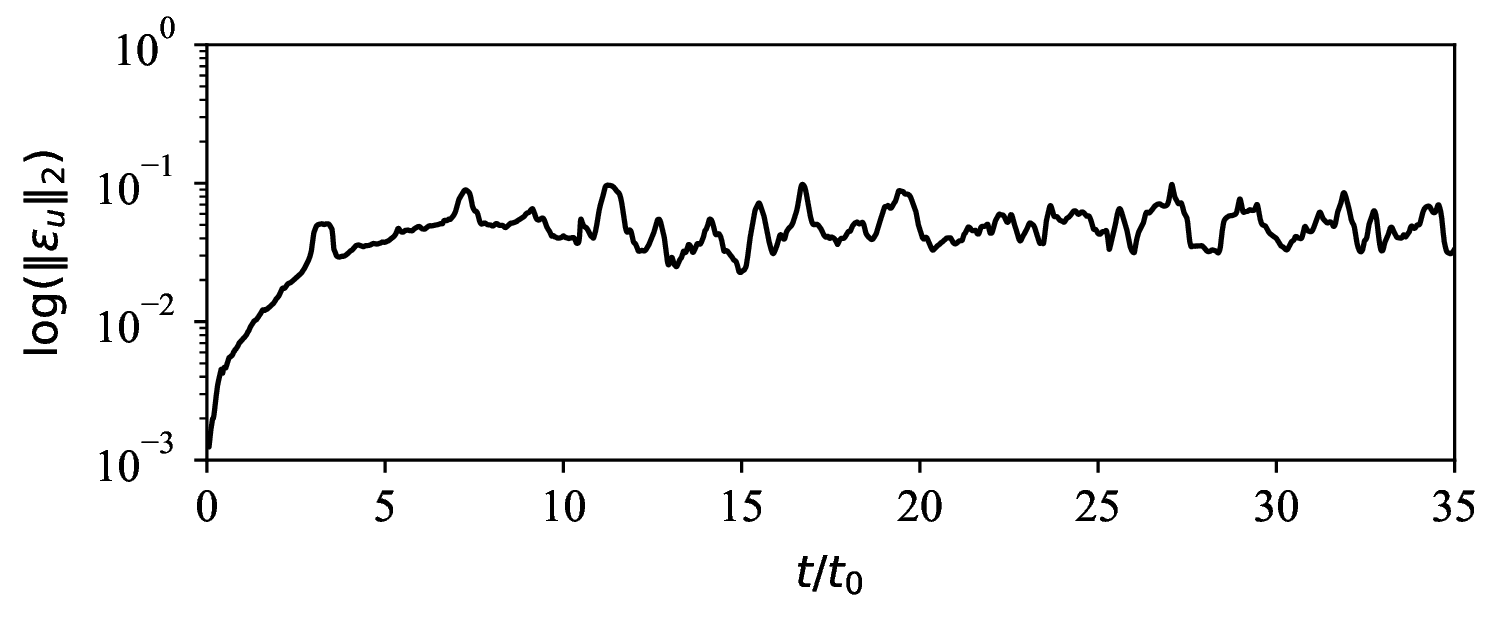}
    \caption{Evolution of the normalised $L_2$ norm of the error in the dominant velocity component, $\|\epsilon_u\|_2$, for the reduced precision computation of the flow around a NACA 0012 airfoil at $4^\circ$ angle of attack in a two-dimensional configuration. The error is shown on a logarithmic scale over a long integration period following the onset of the Kelvin-Helmholtz instability. Time is normalised by $t_0$, the interval spanned by $1/\delta t$ time steps, where $\delta t$ is the time step.}
    \label{fig:logL2_u_FP32}
\end{figure}

Fig.~\ref{fig:logL2_u_FP32} presents the evolution of $\|\epsilon_u\|_2$ on a logarithmic scale. It is evident that the error grows within bounds. During an initial phase, the error grows rapidly, by more than an order of magnitude, as the reduced precision solution departs from the FP64 reference. This rapid growth is a property of the chaotic nature of turbulence. In a chaotic flow, two solutions that initially differ only by a small perturbation, in this case the rounding error, separate exponentially in time. The rate of this separation is set by the largest Lyapunov exponent of the flow. \citet{mohan2017scaling} showed that, for homogeneous isotropic turbulence, this exponent scales with the inverse of the Kolmogorov time scale. Since these eddies have the shortest time scale, the perturbation introduced by rounding is amplified first at the smallest scales of motion. Thereafter, the error saturates and fluctuates for the remainder of the computation. It should be noted that this saturation does not imply that the error is damped. Rather, once the two solutions have decorrelated, their difference can no longer exceed the natural amplitude of the velocity fluctuations themselves \citep{lorenz1969predictability, boffetta2017chaos}. The two computations then represent different realisations of the same statistically stationary flow. Consistent with this, a solution advanced in FP32 beyond this point and then continued in FP64 does not recover the FP64 instantaneous solution. The instantaneous solution is thus lost, although the statistics of the flow may still be preserved. Whether they are preserved depends on where and how the error is introduced. This motivates the sensitivity analyses and the mixed-precision strategies developed in the following sections.

\section{Mixed precision frameworks}\label{sec:Strategies}
A uniform reduction to FP32 fails to reproduce the physics of the wall-bounded configuration, even though the sub-precision error remains bounded. The reduction in precision must therefore be applied selectively. To that end, two mixed precision strategies are discussed in this section: the arithmetic mixed precision (AMP) and the spatial mixed precision (SMP). Each is guided by an analysis of where the sub-precision error originates. AMP is based on how the error depends on the arithmetic of the in-house solver, and SMP on how it is distributed across the regions of the domain.

    \subsection{Arithmetic Mixed Precision (AMP)}\label{sec:AMP}

    \begin{figure}[pos=h]
        \centering
        \includegraphics[width=0.75\linewidth]{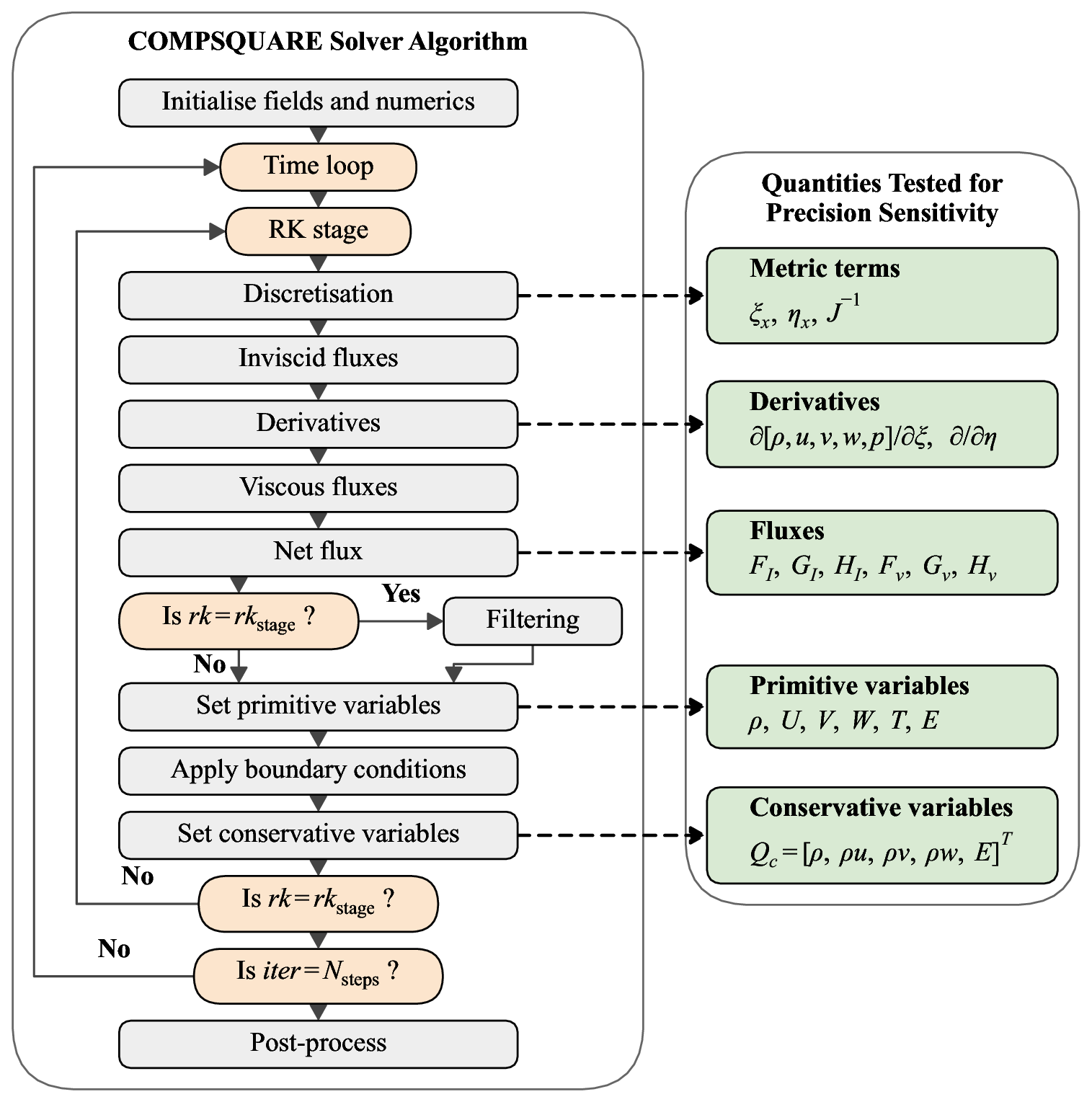}
        \caption{Schematic of the arithmetic's sensitivity to precision analysis adopted in the COMPSQUARE solver. Each multidimensional array representing a selected computational quantity is individually stored in FP32 using an explicit \texttt{kind=4} specification, while all other reals and arithmetic operations remain in FP64 through the \texttt{-r8} compiler flag. This isolates the sensitivity of individual computational quantities to reduced-precision storage.}
        \label{fig:quantities-sensitivity}
    \end{figure}
    
    Having established that the sub-precision error remains bounded, attention is now turned to how this error is distributed among the arithmetic stages of the solver. The primitive variables, the fluxes, the derivatives, the metric terms, and the conservative variables are each stored in dedicated multi-dimensional arrays. The stages at which these quantities are computed and consumed within the solver are shown in Fig.~\ref{fig:quantities-sensitivity}. The objective is to identify the stages that tolerate a reduction in precision without compromising the accuracy or stability of the solver. These quantities are then demoted to FP32, while the remaining quantities are retained in FP64.
    
        \subsubsection{Arithmetic sensitivity of the sub-precision error}\label{sec:arithmetic-sensitivity}
        As discussed in Section~\ref{sec:floating-point-error}, the sub-precision error develops chiefly through accumulation and cancellation. The mechanism that acts on a given quantity depends on how that quantity is computed and consumed within the solver. A quantity that is repeatedly updated over the course of the simulation is exposed to accumulation error. A quantity that is formed by subtracting nearly equal values, or that enters such a subtraction, is exposed to cancellation error. The latter is of particular concern in a time marching scheme, since a cancellation error introduced at one stage is amplified again at every subsequent stage.

         The solver is compiled in FP64, and each quantity of interest is demoted to FP32 in turn. The multi-dimensional arrays associated with the quantities under consideration are stored in FP32 using an explicit \texttt{KIND=4} specification, while the arithmetic is carried out in FP64. This prevents the sub-precision error from every other global and local quantity in the solver from propagating into the quantity of interest. The computation is first advanced from the terminal state of the established FP64 run of the NACA 0012 test case (Section~\ref{sec:NACA}), over about 10 convective time units, until which the normalised $L_2$ norm of the error ceases to change appreciably. Sensitivity is quantified by the normalised $L_2$ norm of the instantaneous dominant velocity component, $\|\epsilon_u\|_2$, evaluated against the FP64 field as defined in Eq.~\eqref{eq:epsilon_u}.

        \begin{table*}[width=\textwidth,cols=7,pos=h]
        \caption{Sensitivity in the instantaneous dominant velocity component after 10 convective time units, for each arithmetic stage
        cast in FP32 with the remainder of the solver retained in FP64, and the
        precision assigned to each stage in AMP.}
        \label{table:quantities-sensitivity-errors}
        \small
        \setlength{\tabcolsep}{4pt}
        \renewcommand{\arraystretch}{1.3}
        \newcommand{\rowgap}{\addlinespace[12pt]}
        \begin{tabular*}{\textwidth}{@{\extracolsep{\fill}} m{2.5cm} r @{\hspace{6pt}} l m{2.2cm} l l c @{}}
        \toprule
        Arithmetic stage & & Equation & Sub-precision\newline error & $\|\epsilon_u\|_2$ & Stability & \begin{tabular}[c]{@{}c@{}}Precision\\ in AMP\end{tabular} \\
        \midrule
        \addlinespace[6pt]
        Metric term\newline construction
            & \tabeq{eq:jacobian}
            & $J^{-1} = \mathbf{x}_{\xi} \cdot \left( \mathbf{x}_{\eta} \times \mathbf{x}_{\zeta} \right)$
            & Cancellation (seeded once)
            & ---                  & Diverged & FP64 \\
        \rowgap
        Derivative\newline evaluation
            & \tabeq{eq:stencil}
            & $\left.\dfrac{\partial \varphi}{\partial \xi}\right|_{i} = \displaystyle\sum_{k=-N}^{N} c_k \, \varphi_{i+k}, \quad \sum_{k} c_k = 0$
            & Rounding
            & $4.77 \cdot 10^{-4}$ & Stable   & FP32 \\
        \rowgap
        Flux construction
            & \tabeq{eq:flux}
            & $\mathbf{F} = \mathbf{F}_{\mathrm{inv}} + \mathbf{F}_{\mathrm{vis}}$
            & Rounding
            & $4.79 \cdot 10^{-4}$ & Stable   & FP32 \\
        \rowgap
        Primitive variables recovery\newline and differentiation
            & \begin{tabular}[c]{@{}r@{}}
                \tabeq{eq:pressure} \\[6pt]
                \eqref{eq:stencil}
              \end{tabular}
            & \begin{tabular}[c]{@{}l@{}}
                $p = (\gamma - 1)\left[\rho E - \tfrac{1}{2}\rho\left(u^2 + v^2 + w^2\right)\right]$ \\[6pt]
                $\left.\dfrac{\partial \varphi}{\partial \xi}\right|_{i} = \displaystyle\sum_{k=-N}^{N} c_k \, \varphi_{i+k}, \quad \sum_{k} c_k = 0$
              \end{tabular}
            & Cancellation\newline (every stage)
            & ---                  & Diverged & FP64 \\
        \rowgap
        Conservative variable update
            & \tabeq{eq:Q-update}
            & $Q^{(s)} = Q^{n} + \Delta t \displaystyle\sum_{k=1}^{s-1} a_{sk} R^{(k)}, \quad s = 1, \dots, N_{RK}$
            & Accumulation
            & $2.23 \cdot 10^{-3}$ & Stable   & FP32 \\
        \addlinespace[6pt]
        \bottomrule
        \end{tabular*}
        \end{table*}

        \noindent Table~\ref{table:quantities-sensitivity-errors} summarizes the outcome of this analysis. For each arithmetic stage, it relates the dominant error mechanism to its effect on the solution, and the resulting choice of precision in AMP. It is evident from the table that the arithmetic stages separate cleanly into two groups. The derivative evaluation, the flux construction, and the conservative variable update remain stable in FP32, whereas the metric term construction and the primitive variable recovery and differentiation diverge outright. 
        
        Of the stable stages, the conservative variable update is the most sensitive and is affected through accumulation. The conservative variables are advanced through the Runge-Kutta update of Eq.~\eqref{eq:Q-update}, in which $Q = [\rho, \rho u, \rho v, \rho w, \rho E]^T$ is the vector of conservative variables and $a_{sk}$ are the coefficients of the scheme with $N_{RK}$ sub-steps. The superscript $n$ denotes the time level, and $(s)$ and $(k)$ denote the Runge-Kutta sub-steps. At every sub-step of every iteration, $Q$ receives a small increment of $\Delta t R$, where $R$ is the residual formed from the spatial derivatives of the total flux and $\Delta t$ is the time step. With a time step of $8 \times 10^{-6}$ for the test case, a large number of such increments are added to $Q$ over the course of the simulation, and the sub-precision error in $Q$ accumulates with each addition. Consequently, the conservative variable update incurs the largest error among the stable stages. The derivatives are evaluated through the stencil of Eq.~\eqref{eq:stencil}, and the fluxes are assembled as in Eq.~\eqref{eq:flux}. Here, $\mathbf{F}$ is the total flux along $\xi$, i.e., the sum of its inviscid and viscous parts ($\mathbf{F}_{\mathrm{inv}}$ and $\mathbf{F}_{\mathrm{vis}}$), with $\mathbf{G}$ and $\mathbf{H}$ defined likewise along $\eta$ and $\zeta$. In contrast to $Q$, both are recomputed once per sub-step from the current field rather than accumulated over time. Their error is therefore limited to the rounding incurred when the result is stored in FP32, and does not grow from one sub-step to the next. Consistent with this, the error isolated in the conservative variables is roughly five times larger than that isolated in the derivatives or the fluxes.

        The two unstable stages are both affected through cancellation. The inverse of the cell Jacobian, $J^{-1}$, which represents the cell volume, is obtained from the scalar triple product of the grid position derivatives in Eq.~\eqref{eq:jacobian}. Here, $\mathbf{x} = (x, y, z)$ is the grid position vector, $(\xi, \eta, \zeta)$ are the computational coordinates, and the subscripts denote partial derivatives (e.g., $\mathbf{x}_\xi = \partial \mathbf{x}/\partial \xi$). The metric terms are then formed as the difference of two derivative terms scaled by $J$. For the static mesh of the present test case, this construction is performed only once, in a preprocessing step. However, on a highly refined or strongly stretched mesh, the grid position derivatives entering Eq.~\eqref{eq:jacobian} correspond to nearly collinear or coincident grid points, so that the triple product reduces to a subtraction of nearly equal quantities. Where the resulting cell volume is small, the sub-precision error carried by ${x}_\xi$, ${x}_\eta$, and ${x}_\zeta$ can dominate the computed value of $J^{-1}$, and the Jacobian, together with every derivative that subsequently divides by it, is rendered erroneous. Although this error is seeded only once, the metric terms are read at every sub-step thereafter, so that a single corrupted cell is sufficient to destabilise the solver. The primitive variables, in contrast, are subject to cancellation at two points in every stage. The first is their recovery from the conservative variables, as in the pressure relation of Eq.~\eqref{eq:pressure}. Here $p$ is the pressure, $\rho$ the density, $(u, v, w)$ the Cartesian velocity components, $\gamma$ the ratio of specific heats, and $E$ the specific total energy. In this relation, the kinetic energy is subtracted from the total energy. The second, and the more severe, is the evaluation of their spatial derivatives in computational space with unit spacing, through the stencil of Eq.~\eqref{eq:stencil}. Here, $\varphi$ is a primitive variable, $i$ is the grid index, and the stencil spans $2N+1$ points with offsets $k$ and coefficients $c_k$. Since the coefficients sum to zero, every derivative is in effect a subtraction of nearly equal neighbouring values. Unlike that in the metric terms, this cancellation is renewed at every stage, as the primitive variables are recovered and differentiated afresh, and the solver consequently diverges.
        
        \subsubsection{AMP strategy implementation}
        Guided by the arithmetic sensitivity analysis, the AMP strategy casts the stages that remain stable in FP32 and keeps the base precision of the solver at FP64. The resulting precision of each stage is listed in the last column of Table~\ref{table:quantities-sensitivity-errors}. In practice, the FP32 arrays are declared explicitly through the \texttt{KIND=4} specification. The remaining arrays and the arithmetic of the solver modules are retained in FP64 by promoting the reals to eight bytes through the \texttt{-r8} compiler flag. The performance gain of AMP does not arise from the higher throughput of the FP32 cores. Under the mixed-mode arithmetic rules of Fortran, an operation with both FP32 and FP64 operands is promoted to FP64 and is hence executed on the FP64 cores of the GPU. The result is then stored in the precision assigned to each array. The smaller footprint of the FP32 arrays nonetheless reduces the runtime memory of the NACA 0012 case by about 14\% on all the GPUs considered. So it reduces the volume of data moved through the memory hierarchy. The gain of AMP thus arises from the higher arithmetic intensity, i.e., more floating-point operations per byte moved. Since AMP does not exploit the FP32 cores, this is a limitation of the strategy. It is addressed in the SMP strategy, in which the FP32 block is executed natively on the FP32 cores.

   \subsection{Spatial Mixed Precision (SMP)}\label{sec:SMP}
    The AMP strategy assigns precision by arithmetic stage. The SMP strategy instead assigns it by region of the flow, guided by how the sub-precision error is distributed across the domain. This distribution depends on the local frequency content of the flow, i.e., on whether small-scale, high-frequency motions are active in a given region. The objective is to identify the regions that tolerate a reduction in precision. These regions are then computed entirely in FP32 (both storage and arithmetic), and only the remaining regions are retained in FP64.

        \subsubsection{Spatial sensitivity of the sub-precision error}\label{sec:spatial-sensitivity}
        To identify where the sub-precision error is most prominent, the FP32 and FP64 computations are advanced from the same initial state for 10 convective time units. The local error in the instantaneous dominant velocity component, $\epsilon_u = |u - u'|$, is then normalised by its range over the domain. Its spatial distribution is compared with two candidate indicators of the regions that require FP64, namely the $Q$-criterion and the magnitude of the strain rate tensor, $\omega$, given as follows:

        \begin{equation}
            Q = \frac{1}{2}\left(\Omega_{ij}\Omega_{ij} - S_{ij}S_{ij}\right),
            \qquad
            \omega = \sqrt{2\, S_{ij} S_{ij}},
            \label{eq:freq}
        \end{equation}

        \noindent where $S_{ij} = 0.5(\partial u_i/\partial x_j + \partial u_j/\partial x_i)$ and $\Omega_{ij} = 0.5(\partial u_i/\partial x_j - \partial u_j/\partial x_i)$ are the strain rate and rotation rate tensors. Regions with $Q > 0$ are those in which rotation dominates strain, i.e., the cores of vortical structures. In contrast, $\omega$ measures the magnitude of the local velocity gradients. Both quantities are evaluated from the initial FP64 flow field.

        \begin{figure}
            \centering
            \includegraphics[width=0.8\linewidth]{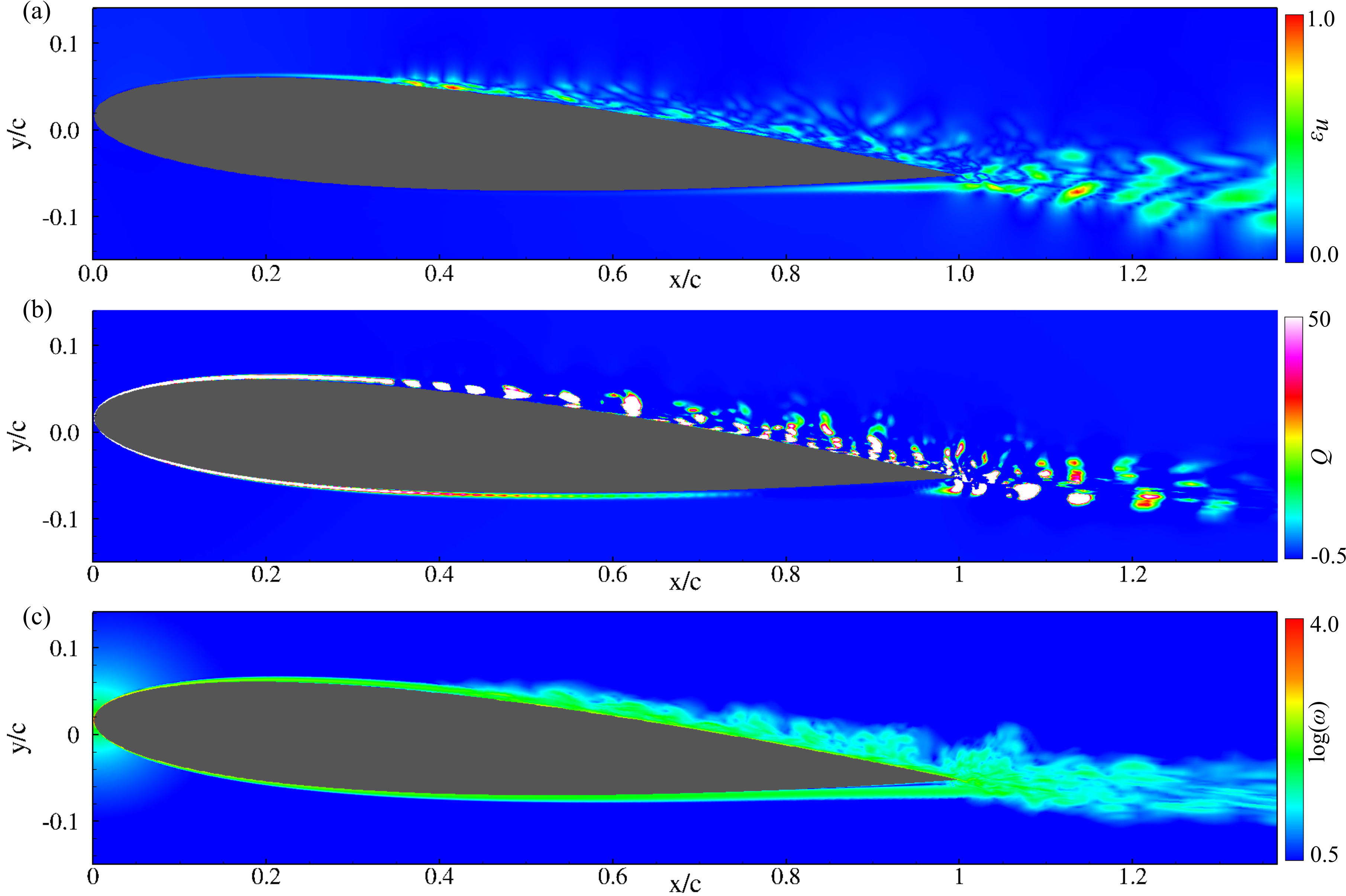}
            \caption{Flow around the NACA 0012 airfoil. (a) Normalised instantaneous error in the dominant velocity component, $\epsilon_u$, after 10 convective time units. (b) $Q$ and (c) $\log(\omega)$, both evaluated from the initial FP64 flow field. The error is large only where the flow is unsteady. $Q$ misses part of these regions and is also large near the leading edge, whereas $\omega$ encloses all of them.}
            \label{fig:spatial-error}
        \end{figure}

        Fig.~\ref{fig:spatial-error} compares the three fields. The error is far from uniformly distributed across the domain. In the free stream and the far field, it remains small and varies slowly. Over the suction and pressure surfaces, the error is small upstream of where the flow becomes unsteady. Downstream of this onset, it rises to a considerably larger level. The error in the wake is similarly large. Hence, the regions of large error coincide with the regions of unsteady flow.

        This correspondence cannot be explained by the rounding itself. Under the standard model of floating-point arithmetic, every operation incurs a relative error bounded by the machine epsilon, irrespective of where in the domain it is performed \citep{higham_accuracy_2002}. The rounding thus seeds a perturbation of comparable relative size at every grid point. The difference lies in how the local flow treats this perturbation. In the free stream and over the attached laminar boundary layer, the flow is steady, and the perturbation is merely advected and dissipated. In the unsteady regions, the flow is chaotic, and the perturbation is amplified. Recall from Section~\ref{sec:error-evolution} that this amplification is fastest at the smallest scales, and that the error saturates once the perturbed and reference solutions decorrelate. The larger saturated error in the wake therefore reflects the larger amplitude of the velocity fluctuations there. A comparable seeding of the small scales by round-off error was also reported by \citet{wang2009spurious} in pseudo-spectral simulations of isotropic turbulence.

        A suitable indicator should hence enclose all the unsteady regions while excluding as much of the steady flow as possible. The $Q$-criterion does not meet this requirement. It identifies the cores of the vortical structures, but not the whole unsteady region around them, and thus misses part of the region of large error. It is also large in regions where the error is small, i.e., near the stagnation point and over the laminar boundary layer upstream of separation on both surfaces. In contrast, $\omega$ is large wherever the error is large, since the unsteady regions are regions of large velocity gradients. The converse does not hold, since $\omega$ is also large in the steady shear near the leading edge and in the attached boundary layer. A threshold on $\omega$ thus encloses all the regions of large error, together with a share of steady regions where FP32 would suffice. It is therefore a conservative criterion for partitioning the domain, and is adopted in the present SMP implementation. A pre-processing criterion that tracks the regions of large error more closely would assign a larger fraction of the domain to FP32. Its development is discussed for future work in Section~\ref{sec:limitations}.

        \subsubsection{SMP strategy implementation}
        In SMP, the precision is assigned by region of the domain rather than by arithmetic stage. The assignment is guided by the finding of Section~\ref{sec:spatial-sensitivity} that the sub-precision error is concentrated in the regions of unsteady vortical flow. These regions are enclosed by a threshold on the strain rate magnitude and are retained in FP64. The remaining regions are assigned to FP32.

        \begin{figure}
            \centering
            \includegraphics[width=0.9\linewidth]{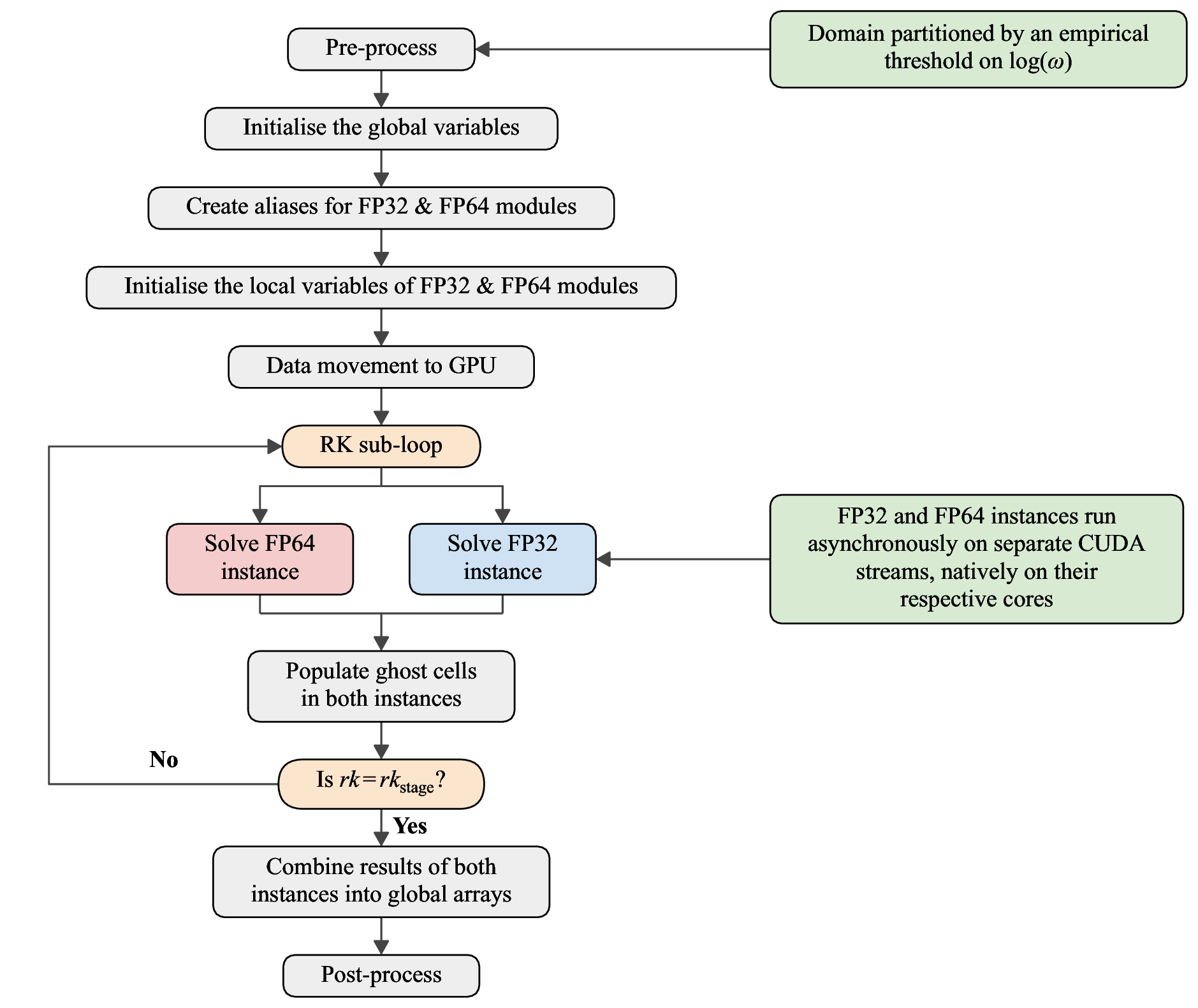}
            \caption{Flowchart of the spatial mixed precision (SMP) strategy. The domain is partitioned into FP64 and FP32 blocks by a threshold on $\log(\omega)$, and the two blocks are advanced concurrently on separate CUDA streams.}
            \label{fig:SMP-Schematic}
        \end{figure}

        Fig.~\ref{fig:SMP-Schematic} illustrates the overall procedure of SMP. In a pre-processing step, the domain is partitioned into blocks based on an empirical threshold on $\log(\omega)$. Blocks above the threshold are assigned to the FP64 region and those below it to the FP32 region. Two solver modules (one in FP32 and one in FP64) are then aliased from a common source, and the local variables of each are allocated in the corresponding precision. The flow field is subsequently transferred to the GPU. Within each Runge-Kutta sub-stage, the FP32 and FP64 blocks are advanced independently. Since the two blocks carry no mutual data dependency during the stage evaluation, they are executed asynchronously on separate CUDA streams. Each block hence runs natively on its own cores, and the FP32 block is advanced at the full FP32 throughput. Each block is padded at the interface with layers of ghost cells, i.e., copies of the adjacent points of the other block. These allow the interior stencils and filtering to be applied up to the interface, so that the order of accuracy of the discretisations is retained across it. After each sub-stage, the ghost cells are populated from the neighbouring block, and the sub-stages are repeated until the stage loop is complete. Finally, the two blocks are merged into the global arrays.

        For the NACA 0012 case, SMP reduces the runtime memory by about 15\%, comparable to AMP. However, the gain of SMP is not bounded by the memory share of any individual array, unlike that of AMP. It instead scales with the fraction of the domain assigned to FP32. The present reduction can grow considerably for configurations in which the vortical regions occupy a smaller share of the domain (e.g., far-field aero-acoustics, attached external flows). The strategy is hence expected to be particularly advantageous for large, memory-bound problems. The present implementation of SMP nonetheless has certain limitations, both in its generality and in the criterion used to partition the domain. These limitations are discussed in Section~\ref{sec:limitations}, and addressing them to generalise the method is the subject of ongoing work.

    \subsection{Alternative formulations}\label{sec:alternativs-formulations}

    The throughput realisable from a given precision depends not only on the format itself but also on how it is implemented in the solver and supported by the hardware. The formulation of a kernel hence limits the benefit it can draw from the reduced precision in the AMP and SMP strategies. Two kernels in the present solver (the implicit filter and the flux evaluation) are limited by their default formulation. An alternative formulation for each of these kernels is described in the following subsections.

        \subsubsection{GEMM Filter (GF)}\label{sec:GF}
        
            \begin{algorithm}
            \caption{GEMM Filter (GF): the implicit filter with TDMA (left) and with cuBLAS GEMM (right).}
            \label{alg:GF}
            \small
            \noindent
            \begin{minipage}[t]{0.48\linewidth}
            \side{Before: implicit filter with TDMA}
            \begin{algorithmic}[1]
            \Statex Setup (once)
            \State Read filter coefficients ${A}$, ${B}$ \Comment{tridiagonal ${A}$}
            \Statex
            \Statex Filtering at $i_{rk}=N_{rk}$
            \For{direction $d \in \{I, J, K\}$}
              \State Allocate ${RHS}$, copy ${Q}_c$ into it \Comment{every call}
              \For{every grid line along $d$} \Comment{one thread per line}
                \State ${RHS} \gets {B}\,{Q}_c$
                \State Solve ${A}\,\hat{{Q}} = {RHS}$ \Comment{TDMA, sequential}
                \State ${Q}_c \gets \hat{{Q}}$ \Comment{in place}
              \EndFor
            \EndFor
            \end{algorithmic}
            \end{minipage}\hfill
            \begin{minipage}[t]{0.48\linewidth}
            \side{After: GF with cuBLAS GEMM}
            \begin{algorithmic}[1]
            \Statex Setup (once)
            \State Read inverse coefficients ${A}^{-1}{B}$ \Comment{banded}
            \State Store ${M}_I, {M}_J, {M}_K$ in band form \Comment{whole run}
            \Statex \hspace{\algorithmicindent}size $N \times (2\mathrm{BW}+1)$, with ${M}={A}^{-1}{B}$
            \Statex
            \Statex Filtering at $i_{rk}=N_{rk}$
            \State Expand band of ${M}_{I,J,K}$ to dense \Comment{zero padded, per call}
            \State ${Q}_{tmp} \gets {M}_I\,{Q}_c$ \Comment{GEMM, $I$-tiled to band}
            \State ${Q}_c \gets {Q}_{tmp}\,{M}_J^{T}$ \Comment{GEMM per $k$-slab}
            \State ${Q}_{tmp} \gets {Q}_c\,{M}_K^{T}$ \Comment{GEMM per equation}
            \State ${Q}_c \gets {Q}_{tmp}$ \Comment{single copy back}
            \end{algorithmic}
            \end{minipage}
            \end{algorithm}

            The implicit filter of Section~\ref{sec:COMPSQUARE} is applied at the final Runge-Kutta stage ($i_{rk} = N_{rk}$) along each grid direction $d \in \{I, J, K\}$. Along every grid line, it takes the form $A\,\hat{Q} = B\, Q_c$, where $Q_c$ is the vector of conservative variables on that line, $\hat{Q}$ is its filtered counterpart, and $A$ (tridiagonal) and $B$ are the filter coefficient matrices. In the default approach (left column of Algorithm~\ref{alg:GF}), this system is solved with the Thomas algorithm, i.e., the tridiagonal matrix algorithm (TDMA). Each grid line is assigned to a single thread, which solves the system sequentially. In addition, a work array for the right-hand side, $RHS = B\,Q_c$, is allocated and populated at every call. The serial dependency of TDMA precludes an efficient use of the GPU, and the benefit of reduced precision in this step is correspondingly limited (Section~\ref{sec:NACA0012-roofline-analysis}). Parallel alternatives, such as cyclic and parallel cyclic reduction, reduce the number of sequential steps to $O(\log n)$. However, they require synchronisation at every step and remain bound by memory latency on the GPU \citep{zhang2010fast}.
        
            A different approach is hence adopted (right column of Algorithm~\ref{alg:GF}). Since $A$ and $B$ remain fixed throughout the computation, the filter operator $M = A^{-1}B$ is precomputed once, so that $\hat{Q} = M\,Q_c$. \citet{tutkun2012gpu} employed a similar precomputed inverse, applied through the cuBLAS library, for compact finite difference schemes on the GPU. Since $A$ is strictly diagonally dominant for $|\alpha_f| < 0.5$, the entries of $A^{-1}$ decay exponentially away from the diagonal \citep{demko1984decay}. Entries below a chosen tolerance are thus discarded, and $M$ is retained only within a band of half-width $\mathrm{BW}$. The operators for the three directions ($M_I$, $M_J$, and $M_K$) are stored on the GPU in this band form for the entire run. Each occupies $N \times (2\mathrm{BW}+1)$ entries, where $N$ is the number of points along the corresponding direction, which is far fewer than a dense $N \times N$ matrix. At each filtering step, the bands are expanded into the zero-padded dense form required by the general matrix–matrix multiplication (GEMM) routines of cuBLAS. The filtering is thereby recast as three successive GEMMs, one along each direction, with $Q_{tmp}$ as an intermediate work array. This raises the arithmetic intensity of the filtering kernels and moves them close to or beyond the ridge point on all the GPUs considered (Section~\ref{sec:NACA0012-roofline-analysis}). The GEMMs are evaluated in terms of the precision of the filtered quantities. In FP64, they are executed on the FP64 tensor cores of the A100, the H200, and the B200, which perform full IEEE FP64 arithmetic, and on the FP64 cores of the other GPUs. In FP32, they are executed on the FP32 cores. This formulation is henceforth referred to as the GEMM Filter (GF).
        
        \subsubsection{Total Flux (TF)}\label{sec:TF}
        
            \begin{algorithm}
            \caption{Total Flux (TF)}
            \label{alg:tf}
            \small
            \begin{minipage}[t]{0.48\linewidth}
            \side{Before: separate derivative and flux loops}
            \begin{algorithmic}[1]
            \For{$i_{rk} = 1$ to $N_{rk}$} \Comment{Runge--Kutta stages}
              \State \rt{DiscretizationIJK} \Comment{store $U_i,\dots,T_i,E_i,P_i$}
              \State \rt{Inviscid\_loop} \Comment{inviscid ${F},{G},{H}$}
              \State \rt{Viscous\_loop} \Comment{reads stored derivatives}
              \sub $\mu$, $\tau_{ij}$, $q_j$, viscous fluxes added
              \State \rt{Netflux\_loop} \Comment{${R}$ from flux derivatives}
              \If{$i_{rk} = N_{rk}$}
                \State \rt{Filter\_calls}
              \EndIf
              \State \rt{Set\_primitives}, \rt{Set\_BCs}, \rt{Set\_Fluxes}
            \EndFor
            \end{algorithmic}
            \end{minipage}\hfill
            \begin{minipage}[t]{0.48\linewidth}
            \side{After: TF, fused total-flux kernels}
            \begin{algorithmic}[1]
            \Statex Setup (once): \rt{Neigh\_preproc} \Comment{neighbour tables, stencil selector}
            \For{$i_{rk} = 1$ to $N_{rk}$} \Comment{Runge--Kutta stages}
              \State \rt{Total\_flux\_boun} \Comment{boundary points, 3D only}
              \State \rt{Netflux\_boun} \Comment{boundary points}
              \State \rt{Total\_flux\_int} \Comment{async}
              \sub $\partial(u,v,w,T)$ inline, 5-point stencil
              \sub $\mu$, $\tau_{ij}$, $q_j$;\ ${F},{G},{H} \gets$ inviscid $+$ viscous
              \State \rt{Netflux\_int}: ${R} \gets \partial_\xi{F} + \partial_\eta{G} + \partial_\zeta{H}$ \Comment{async}
              \If{$i_{rk} = N_{rk}$}
                \State \rt{Filter\_calls}
              \EndIf
              \State \rt{Set\_primitives}, \rt{Set\_BCs}, \rt{Set\_Fluxes}
            \EndFor
            \Statex \textit{No stored derivative arrays: fewer kernels, less memory}
            \end{algorithmic}
            \end{minipage}
            \end{algorithm}

            The second formulation, also explored by~\citet{jammy2019performance}, concerns the kernels that evaluate the fluxes. In the default approach of the solver (left column of Algorithm~\ref{alg:tf}), the inviscid and viscous fluxes are assembled in separate stages. This allows each to be discretised to its own order of accuracy, and the inviscid fluxes to be evaluated in a skew-symmetric split form. The spatial derivatives of the primitive variables along each computational direction are first computed and stored in dedicated global arrays ($U_i, \dots, T_i, E_i, P_i$). These arrays are subsequently read back to form the dynamic viscosity $\mu$, the viscous stress tensor $\tau_{ij}$, and the heat flux $q_j$, from which the viscous fluxes are added. The residual $R$ is then formed from the derivatives of the total fluxes. This staging holds many derivative and intermediate flux arrays in memory, and every Runge--Kutta stage ($i_{rk} = 1, \dots, N_{rk}$) streams them through global memory. Since the evaluation is memory-bound on the GPU, this traffic rather than the arithmetic dictates the cost of a stage.
        
            In the TF formulation (right column of Algorithm~\ref{alg:tf}), the inviscid and viscous contributions are evaluated together in a single total flux kernel. The derivatives of the velocity components $(u, v, w)$ and the temperature $T$ are not stored. They are instead evaluated locally at each grid point from the explicit five-point stencil and consumed immediately in registers. From them, $\mu$, $\tau_{ij}$, $q_j$, and the contravariant total fluxes ($F$, $G$, and $H$ along $\xi$, $\eta$, and $\zeta$) are formed. The kernel hence reads only the primary flow variables and writes only the total fluxes. The neighbour indices and stencil coefficients are precomputed once in a preprocessing step. The grid points are split into boundary points, where one-sided stencils apply, and interior points, where the central stencil applies. Each set is evaluated in its own kernel, and the two kernels run asynchronously on the GPU.
        
            TF thus eliminates the derivative and intermediate flux arrays, together with their memory footprint and traffic, and reduces the number of kernels launched per stage. For the NACA~0012 test case, TF requires about $10\%$ less runtime memory than the default approach. It reduces the kernel launches per RK stage from $57$ to $28$. This comes at the cost of a modest increase in redundant arithmetic, which raises the arithmetic intensity of the affected kernels. The local evaluation applies only to the explicit schemes used in this study. The compact schemes retain the staged evaluation, since their derivatives are obtained by solving a linear system rather than from a local stencil. The effect of both GF and TF on the computational performance is examined ahead.

\section{Roofline analysis driven estimation framework}\label{sec:roofline-estimator}
The computational gains of the AMP and SMP strategies, and of the GF and TF formulations, are not a property of the precision alone. It depends jointly on the problem, the solver algorithm, and the GPU architecture. This section examines these dependencies in two steps. A kernel-level roofline analysis of the FP64 solver is performed for the NACA 0012 test case (Section~\ref{sec:NACA}) on six GPU architectures (V100, RTX 6000 Ada, RTX PRO 6000, A100, H200, and B200). These span four generations released since 2017, and include both server-grade (V100, A100, H200, and B200) and workstation-grade (RTX 6000 Ada and RTX PRO 6000) GPUs. The analysis identifies which characteristics of the problem, the architecture, and the algorithm decide whether a reduction in precision is beneficial. Building on it, a framework is developed to estimate the speed-up of AMP and SMP before either strategy is implemented. The accuracy and the measured gains of the strategies are then assessed in Section~\ref{sec:results}.

\subsection{Roofline analysis}\label{sec:NACA0012-roofline-analysis}
    The roofline analysis of each kernel requires two quantities, the arithmetic intensity $I$ and the roofline parameter $\beta$ given as,
    \begin{equation}
    I = \frac{F}{D}, \qquad \beta = \frac{D}{\eta\, B\, T},
    \label{eq:I-beta}
    \end{equation}
    where $F$ is the number of floating-point operations performed, $D$ is the volume of data transferred between the DRAM and the streaming multiprocessors, $T$ is the execution time of the kernel, and $B$ is the peak DRAM bandwidth of the architecture. The arithmetic intensity is hence the number of floating-point operations performed per byte of data moved. It is set by how the algorithm is formulated, and is thus a property of the kernel largely independent of the hardware. In contrast, $\beta$ is a property of the execution of the kernel on a particular architecture. It is the fraction of the kernel runtime accounted for by data movement at the bandwidth achievable on that architecture.

    The peak bandwidth $B$ is not attained in practice, even by a kernel that only streams data. Following \citet{lo2014roofline} and \citet{yang2020hierarchical}, the roofline is therefore constructed from empirically attainable bandwidth rather than nominal ceilings. The factor $\eta$ denotes the achievable fraction of $B$, and is taken as the highest sustained bandwidth over all kernels $r$ of the computation,
    \begin{equation}
    \eta = \frac{1}{B} \max_{r} \left( \frac{D_r}{T_r} \right).
    \label{eq:eta}
    \end{equation}
    Normalising by $\eta B$ ensures that $\beta = 1$ for a kernel limited entirely by the achievable bandwidth. A lower $\beta$ thus indicates that the kernel does not saturate the bandwidth available in practice.

    The quantities $F$, $D$, and $T$ of each kernel are obtained from hardware performance counters collected with the NVIDIA Nsight Compute profiler (ncu), following the methodology of \citet{yang2020hierarchical}. The counters are collected for the FP64 computation in two separate profiling passes. The first records the floating-point operations, and the second records the data transferred and the execution time using the following settings.

    \begin{itemize}
        \item \textbf{Floating-point operation count ($F$):}\newline
        The additions, multiplications, and fused multiply-adds (FMA) executed on the CUDA cores are recorded for FP64, FP32, and FP16 (prefixes d, f, and h) through
        \par{\texttt{sm\_\_sass\_thread\_inst\_executed\_op\_\{d,f,h\}\{add,mul,fma\}\_pred\_on.sum}}\par
        The GEMMs of GF, executed on the FP64 tensor cores of the A100, H200, and B200, are recorded through
        \par{\texttt{sm\_\_inst\_executed\_pipe\_tensor\_op\_\{dmma,hmma,hmma\_v2,hmma\_type\_hfma2\}.sum}}\par
        \begin{itemize}
            \item Each tensor-core instruction issued per warp of 32 threads performs $2\,M_s N_s K_s$ operations for its matrix shape $M_s \times N_s \times K_s$, identified from \texttt{sass\_\_inst\_executed\_per\_opcode}
            \item $F$ follows from Eq.~\eqref{eq:flop-count}, with FMA counted twice and $N_{s,\mathrm{mma}}$ the number of tensor-core instructions of shape $s$. Default profiler settings suffice, as instruction counts are independent of clocks and caches.
        \end{itemize}
        \begin{flalign}
            & F = \sum_{p\,\in\,\{\mathrm{d},\mathrm{f},\mathrm{h}\}} \left( N_{p,\mathrm{add}} + N_{p,\mathrm{mul}} + 2N_{p,\mathrm{fma}} \right) + \sum_{s} 2\,M_s N_s K_s\, N_{s,\mathrm{mma}}. &&
            \label{eq:flop-count}
        \end{flalign}

        \item \textbf{Data transferred ($D$) and execution time ($T$):}\newline
        $D$ is recorded with the counter \texttt{dram\_\_bytes.sum} and $T$ with \texttt{gpu\_\_time\_duration.sum}. Both are recorded in a separate profiling pass from $F$, so that each kernel runs once without replay.
        
        \begin{itemize}
            \item Two defaults of ncu are disabled to match a production run. The option \texttt{--clock-control none} keeps the boost clock instead of the base clock. The option \texttt{--cache-control none} keeps the L2 contents between kernels, since flushing them overestimates $D$ (notably on the large L2 of the RTX 6000 Ada).
        \end{itemize}
    \end{itemize}

    \noindent Both passes cover a window of consecutive launches that includes every kernel in one time step. Initial launches are skipped to exclude warm-up effects. The aggregate values of $I$ and $\beta$ over one iteration (all RK substages included) are obtained as time-weighted averages over its kernels:
    \begin{equation}
    I_{\mathrm{aggregate}} = \frac{\sum_r F_r}{\sum_r D_r},
    \qquad
    \beta_{\mathrm{aggregate}} = \frac{\sum_r D_r}{\eta\, B \sum_r T_r},
    \label{eq:aggregate-I-beta}
    \end{equation}
    where the summation runs over each kernel $r$.

    \begin{table}[width=\linewidth,cols=10,pos=!htbp]
    \caption{Hardware ceilings and aggregate roofline metrics of the FP64 NACA 0012 computation on each architecture, for the default, GF, and TF implementations. A dash denotes an architecture without FP64 tensor cores.}
    \label{table:ai-beta-NACA}
    \small
    \begin{tabular*}{\tblwidth}{@{} L CCC CCC CCC @{}}
    \toprule
     & & \multicolumn{2}{c}{$P_{64}$ (TFLOP/s)} & \multicolumn{3}{c}{$I$ (FLOP/byte)} & \multicolumn{3}{c}{$\beta$} \\
    \cmidrule(lr){3-4} \cmidrule(lr){5-7} \cmidrule(lr){8-10}
    GPU & $B$ (TB/s) & CUDA cores & Tensor cores & Default & GF & TF & Default & GF & TF \\
    \midrule
    V100         & $0.90$ & $7.0$  & --     & $0.30$ & $0.80$ & $0.47$ & $0.67$ & $0.67$ & $0.59$ \\
    RTX 6000 Ada & $0.96$ & $1.4$  & --     & $0.36$ & $0.91$ & $0.64$ & $0.82$ & $0.62$ & $0.78$ \\
    RTX PRO 6000 & $1.79$ & $2.0$  & --     & $0.39$ & $0.93$ & $0.73$ & $0.83$ & $0.48$ & $0.69$ \\
    A100         & $1.94$ & $9.7$  & $19.5$ & $0.42$ & $0.96$ & $0.67$ & $0.55$ & $0.57$ & $0.47$ \\
    H200         & $4.80$ & $34.0$ & $67.0$ & $0.39$ & $0.93$ & $0.67$ & $0.46$ & $0.49$ & $0.33$ \\
    B200         & $8.00$ & $37.0$ & $37.0$ & $0.39$ & $0.92$ & $0.69$ & $0.35$ & $0.35$ & $0.26$ \\
    \bottomrule
    \end{tabular*}
    \end{table}

\begin{figure}[pos=!htbp]
        \centering
        \includegraphics[width=\linewidth,height=0.75\textheight,keepaspectratio]{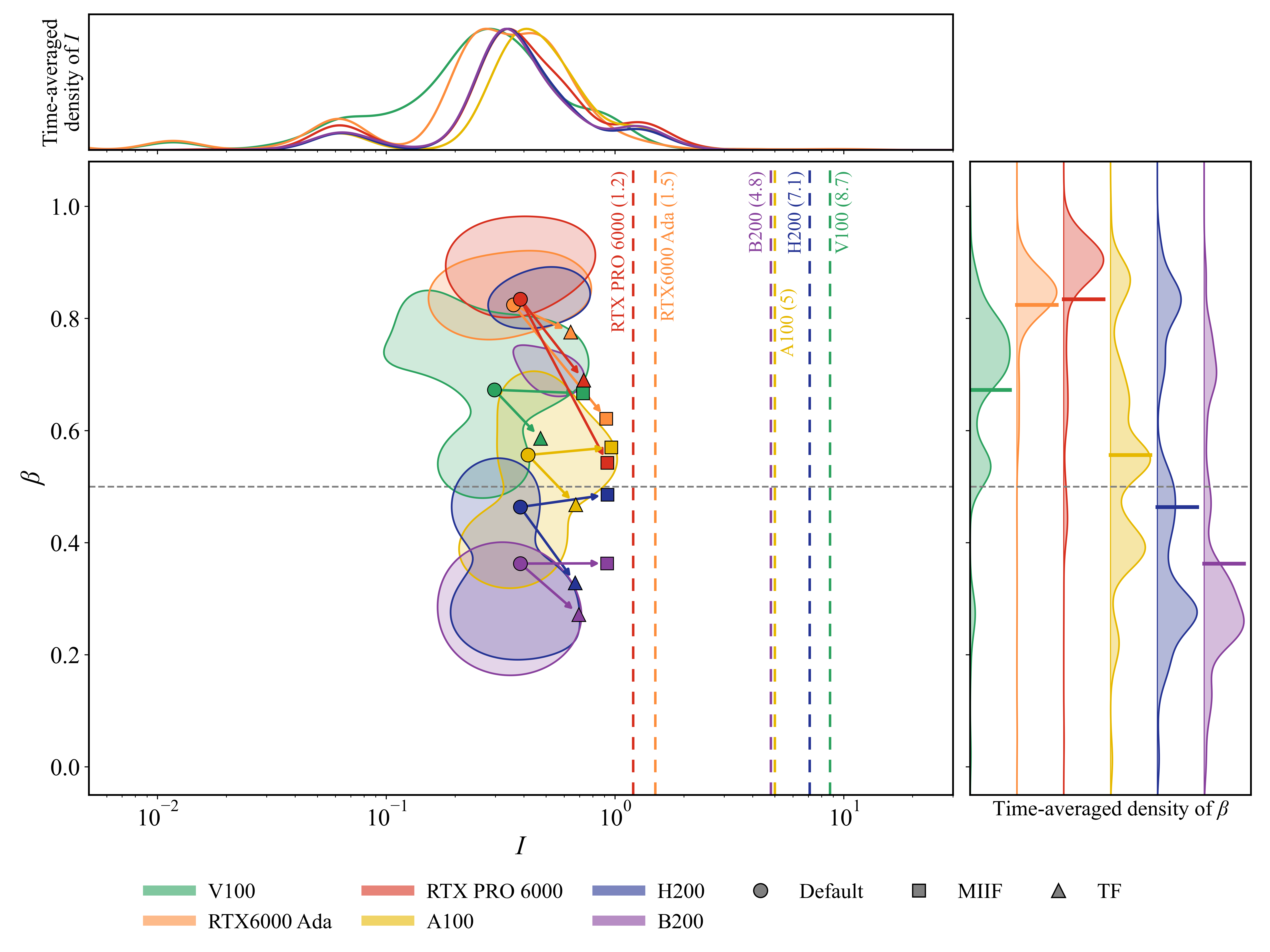}
        \caption{Arithmetic intensity, $I$, and roofline parameter, $\beta$, of the FP64 computation on six GPU architectures. The shaded regions enclose 50\% of the runtime of the kernels of the default implementation. The marginal plots show the runtime-weighted distributions of $I$ (top) and $\beta$ (right), with the bars marking the aggregate value of $\beta$. The markers give the aggregate values for the default (circles), GF (squares), and TF (triangles) implementations, and the arrows show the shift from the default implementation to each alternative. The vertical dashed lines mark the ridge point of each architecture, with its arithmetic intensity in FLOP/byte, and the horizontal dashed line marks $\beta = 0.5$. The distribution of $I$ is nearly identical on all architectures, whereas that of $\beta$ differs widely.}
        \label{fig:AI-beta-quadrant}
    \end{figure}

    Fig.~\ref{fig:AI-beta-quadrant} presents the runtime-weighted distribution of the kernels in the $I$--$\beta$ plane for the FP64 computation on the six architectures considered in this study. Each kernel of the default implementation is weighted by its share of the total runtime, and a kernel density estimate of this weighted distribution is constructed. The shaded region encloses the kernels accounting for 50\% of the runtime, and hence marks where the computation spends most of its time. In Fig.~\ref{fig:AI-beta-quadrant}, the panels above and to the right show the marginal distributions of $I$ and $\beta$. The markers give the aggregate values of Eq.~\eqref{eq:aggregate-I-beta} for the default, GF, and TF implementations. The arrows thus show how each alternative formulation (GF and TF) shifts the computation towards higher aggregated arithmetic intensity, $I$. Table~\ref{table:ai-beta-NACA} consolidates these aggregate values with the peak DRAM bandwidth and FP64 throughput of each architecture.

    The distribution of $I$ is nearly identical on all six architectures, consistent with $I$ being a property of the algorithm. On every architecture, the aggregate $I$ of the default implementation lies well below the ridge point. The computation is hence largely memory-bound. In contrast, the distribution of $\beta$ differs widely between the architectures. Since $\beta$ depends on how a given algorithm and problem execute on an architecture, it reflects all three together. The aggregate $\beta$ broadly decreases as the memory bandwidth increases. It is highest on the RTX 6000 Ada and the RTX PRO 6000, which have GDDR memory, and lowest on the H200 and the B200, which have HBM3e. However, the bandwidth alone does not set $\beta$. The RTX PRO 6000 and the A100 have a comparable peak bandwidth, yet a markedly different $\beta$. What matters is whether the kernels of the present problem can saturate the available bandwidth. A higher bandwidth needs more data in flight to be saturated. The NACA~0012 case with about 17 million grid points is sized to saturate the bandwidth of the V100 and the RTX~6000~Ada. The same case is run on the other architectures for a direct comparison. On these architectures, its kernels may not keep enough data in flight to saturate the larger bandwidth. A lower $\beta$ there thus reflects the present problem size rather than a limitation of the hardware. Hence $\beta$ indicates whether a given combination of algorithm, problem and architecture saturates the available bandwidth. A high $\beta$ implies that the runtime is governed by data movement. The smaller volume of data moved in a lower precision then translates directly into a shorter runtime, and such a combination is well suited to mixed precision.

    \begin{figure}[pos=!htbp]
        \centering
        \includegraphics[width=\linewidth,height=0.75\textheight,keepaspectratio]{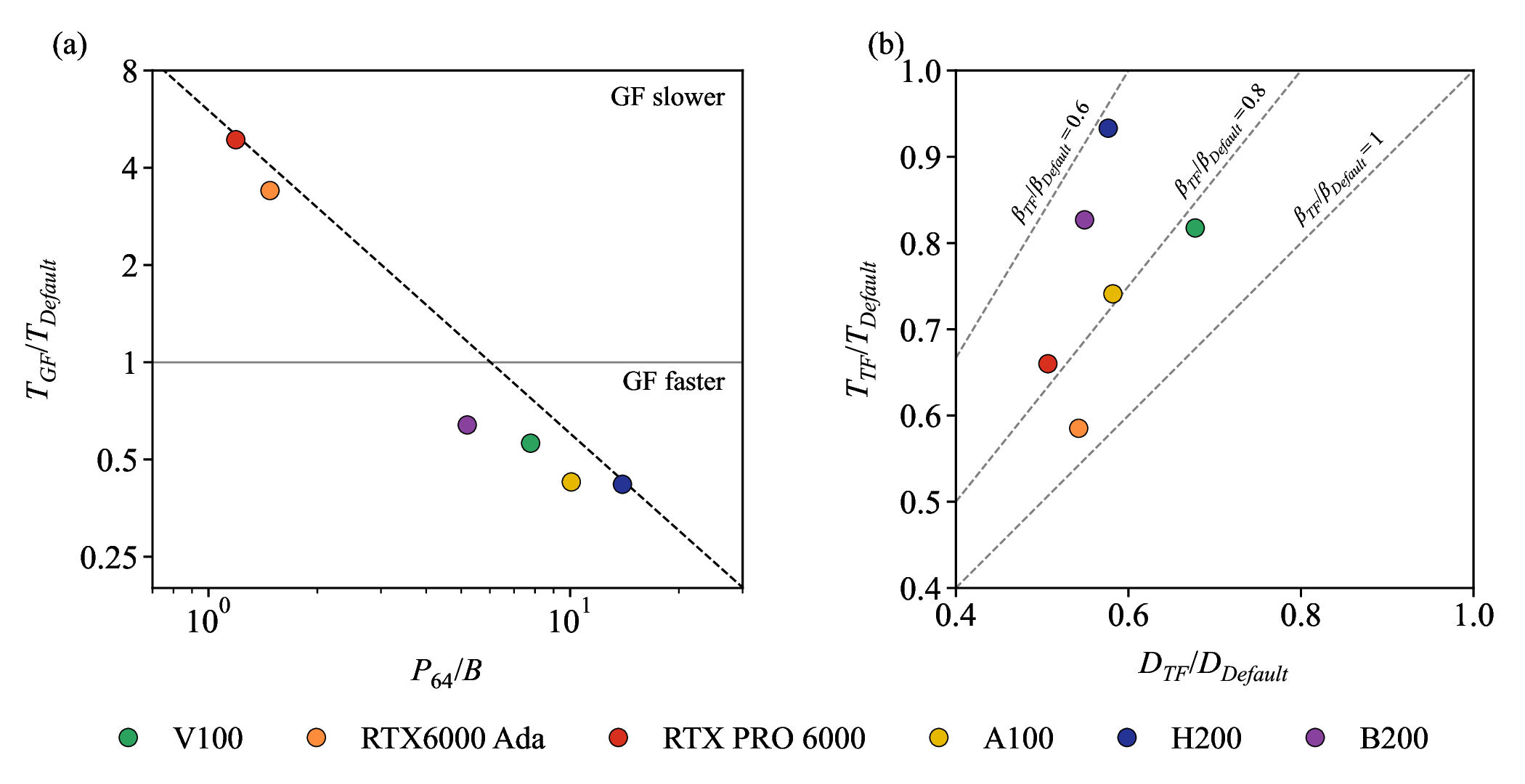}
        \caption{Effect of the GF and TF formulations on the kernels they change, for the FP64 computation of the NACA 0012 case. (a) Filtering time of GF relative to the default implementation, against $P_{64}/B$. The dashed line, $T_{\mathrm{GF}}/T_{\mathrm{Default}} = (F/D)/(P_{64}/B)$, is the ratio expected with the matrix multiplications of GF limited by $P_{64}$ and the default filtering kernels limited by $B$. (b) Time against bytes moved by the kernels changed by TF, relative to the default implementation. The solid, dashed, and dotted lines correspond to $\beta$ unchanged, 20\% lower, and 40\% lower. GF halves the filtering time on the server-grade GPUs but slows it on the workstation GPUs, while TF saves time only where $\beta$ is high.}
        \label{fig:GF-tf-trends}
    \end{figure}

    Fig.~\ref{fig:AI-beta-quadrant} characterises the solver as a whole. Fig.~\ref{fig:GF-tf-trends} focuses instead on the kernels changed by each formulation (the filtering kernels for GF and the flux kernels for TF) in the FP64 computation of the NACA~0012 case. The two formulations act through different mechanisms, and each is hence shown in a separate panel. GF replaces the filtering with matrix multiplications, so its effect is governed by the arithmetic throughput of the cores. Fig.~\ref{fig:GF-tf-trends}(a) plots the filtering time of GF relative to the default implementation, $T_{GF}/T_{Default}$, against the ratio $P_{64}/B$ of the peak FP64 throughput to the memory bandwidth of each architecture. This ratio is the FP64 ridge point of the architecture. The dashed line gives the ratio expected when the matrix multiplications of GF are limited by $P_{64}$ and the default filtering kernels are limited by $B$, i.e., $T_{GF}/T_{Default} = (F/D)/(P_{64}/B)$. GF is hence expected to be faster wherever this line falls below unity. The measured ratios follow the dashed line on all six architectures. On V100, A100, H200 and B200, GF gives about a $2\times$ speedup of the filtering. These architectures offer a high FP64 throughput relative to their bandwidth, and the matrix multiplications of GF are limited by this throughput. On RTX~6000~Ada and RTX~PRO~6000, in contrast, GF causes a $3.5$--$4.5\times$ slowdown. Their FP64 throughput is only one sixty-fourth of their FP32 throughput, and the additional FP64 arithmetic of GF outweighs the gain in parallelism. The choice of GF thus depends on both the architecture and the precision of the arithmetic. On the workstation architectures, GF is detrimental whenever the filtering is performed in FP64, as in the FP64 build and in the FP64 block of SMP. In FP32, the filtering runs at the much higher FP32 throughput, and the penalty does not arise.

    TF, in contrast, leaves the arithmetic unchanged and reduces the bytes moved. Its effect is hence governed by two factors, i.e., the reduction in DRAM traffic and the extent to which the kernels saturate the bandwidth measured by $\beta$. Fig.~\ref{fig:GF-tf-trends}(b) plots the time of the flux kernels changed by TF against the bytes they move, both relative to the default implementation. The solid diagonal corresponds to an unchanged $\beta$, where the runtime falls in proportion to the bytes moved. The dashed and dotted lines correspond to a $\beta$ lower by $20\%$ and $40\%$. The distance of a point above the diagonal hence shows how much of the reduction in bytes is lost to a lower $\beta$. TF reduces the DRAM traffic of the flux kernels by $30$-$50\%$ on all six architectures. The reduction in runtime, however, differs widely. It is largest on RTX~6000~Ada and RTX~PRO~6000 with GDDR memory, followed by A100 and V100 with HBM2e and HBM2 memory. On H200 and B200 with HBM3e memory, it is markedly smaller, and marginal on H200. This follows directly from the values of $\beta$ in Fig.~\ref{fig:AI-beta-quadrant}. A reduction in the bytes moved shortens the runtime only to the extent that data movement governed the runtime in the first place. Where the bandwidth is not saturated, as on H200 and B200 for the present problem, the bytes saved do not translate into time saved. A high $\beta$ is hence essential for TF to be effective.
    
    Taken together, the present analysis suggests three questions to be asked of a given combination before mixed precision is adopted, i.e., (a) whether $\beta$ is high, so that a reduction in the bytes moved reduces the runtime, (b) how far the kernels lie from the ridge point, and whether the reduced-precision arithmetic can be executed natively, and (c) whether the formulation of each kernel suits the throughput of the architecture in the precision in which it is executed.

\subsection{Estimation framework}\label{sec:estimator}
    Building on the preceding roofline analysis, this section proposes a framework that predicts the speed-up of AMP and SMP before either is implemented. The estimate indicates how well a given solver suits the proposed mixed-precision strategies on the flow problem and hardware of interest. The framework is hence intended as a screening tool to identify whether significant savings are possible. Any savings it predicts must still be confirmed by measurement.

\begin{figure}
        \centering
        \includegraphics[width=0.95\linewidth]{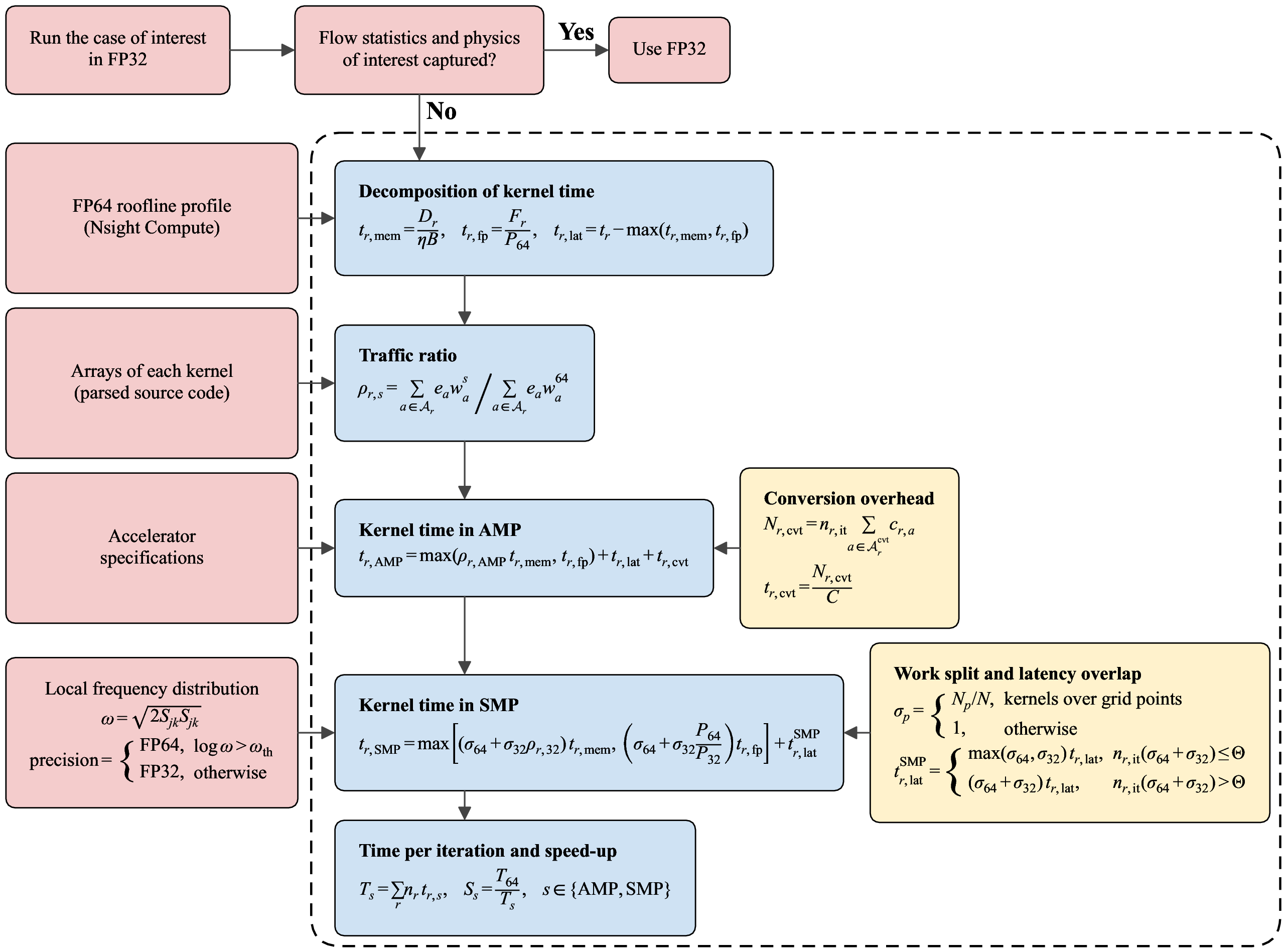}
        \caption{Flowchart of the framework used to estimate the speed-up and memory savings of the AMP and SMP strategies for a given solver, problem, and accelerator, before either strategy is implemented. The estimation model is enclosed in the dashed box.}
        \label{fig:estimator-flowchart}
    \end{figure}

    Fig.~\ref{fig:estimator-flowchart} shows the steps of the framework. The first step is to run the case of interest in FP32 and check whether it captures both the flow statistics and the instantaneous physics of interest. If it does, FP32 offers the largest gains and no mixed-precision strategy is needed. If it does not, as for the NACA~0012 airfoil in Section~\ref{sec:NACA}, the gains of AMP and SMP are estimated in six steps. Step~1 gathers the inputs from the accelerator, the solver, and its FP64 roofline profile. Step~2 splits the measured time of each kernel into memory, compute, and latency components. Step~3 defines the work fractions of the two SMP blocks. Steps~4 and 5 estimate the kernel time under AMP and SMP, respectively. Step~6 sums the kernel times over all kernels to give the time per iteration and the speed-up.

    \paragraph{\textbf{Step 1 - Inputs}}\leavevmode\\
    The first step gathers three inputs, i.e., (a) the specifications of the accelerator, which set the time limits of each kernel, (b) the structure of the solver, which sets how each kernel changes under a strategy, and (c) a profile of the FP64 solver, which gives the baseline that is rescaled.\\
    
    \noindent (a) From the accelerator specifications:
    \begin{list}{}{\setlength{\labelwidth}{2.6cm}\setlength{\labelsep}{0.3cm}%
      \setlength{\leftmargin}{2.9cm}\setlength{\itemindent}{0pt}%
      \setlength{\itemsep}{2pt}\setlength{\topsep}{4pt}%
      \renewcommand{\makelabel}[1]{#1\hfil}}
        \item[$B$, $P_{64}$, $P_{32}$] the peak DRAM bandwidth and the peak FP64 and FP32 throughput. These bound the time spent moving data and computing.
        \item[$n_{cvt}$, $N_{SM}$, $f_{clk}$] the FP32$\leftrightarrow$FP64 conversions per cycle per SM, the number of SMs, and the clock frequency. These set the conversion cost in AMP.
        \item[$n_{thr}$] the maximum number of resident threads per SM. This sets whether the two SMP blocks can run concurrently.
    \end{list}
    
    \noindent (b) From the structure of the solver, obtained by parsing the source code and mapping each kernel $r$ to its loop nest:
    \begin{list}{}{\setlength{\labelwidth}{2.6cm}\setlength{\labelsep}{0.3cm}%
      \setlength{\leftmargin}{2.9cm}\setlength{\itemindent}{0pt}%
      \setlength{\itemsep}{2pt}\setlength{\topsep}{4pt}%
      \renewcommand{\makelabel}[1]{#1\hfil}}
        \item[$\mathcal{A}_r$, $e_a$, $w_a^s$] the distinct arrays in the loop body, their number of elements, and their bytes per element under strategy $s$. These give the change in DRAM traffic.
        \item[$\mathcal{A}_r^{cvt}$, $c_{r, a}$] the arrays stored in FP32 in AMP but in FP64 in the FP64 build, and their number of references in the loop body. These give the number of conversions in AMP.
        \item[$n_{r,it}$] the number of loop iterations. This scales the conversions in AMP and the thread demand in SMP.
    \end{list}
    
    \noindent (c) From the two roofline profiling passes of Section~\ref{sec:NACA0012-roofline-analysis}, for every kernel $r$ launched within one time step:
    \begin{list}{}{\setlength{\labelwidth}{2.6cm}\setlength{\labelsep}{0.3cm}%
      \setlength{\leftmargin}{2.9cm}\setlength{\itemindent}{0pt}%
      \setlength{\itemsep}{2pt}\setlength{\topsep}{4pt}%
      \renewcommand{\makelabel}[1]{#1\hfil}}
        \item[$n_r$, $t_r$] the launches per time step and the execution time per launch. These form the FP64 baseline.
        \item[$D_r$, $F_r$] the DRAM traffic and the FP64 operations per launch. These give the memory and compute components of $t_r$.
        \item[$\eta$] the achievable fraction of $B$. This corrects the peak bandwidth to that attainable in practice.
    \end{list}
    
    \vspace{0.5cm} \noindent Steps~2 to 5 are evaluated for each kernel $r$ from these inputs.

    \paragraph{\textbf{Step 2 - Decomposition of kernel time}}\leavevmode\\
    Following the roofline model of \citet{williams2009roofline}, the measured time $t_r$ of kernel $r$ is bounded below by two components. The memory component $t_{r,\mathrm{mem}}$ is set by the DRAM traffic and the achievable bandwidth. The compute component $t_{r,\mathrm{fp}}$ is set by the floating-point operations and the peak FP64 throughput. The part of the measured time beyond the larger of the two is taken as a residual latency component $t_{r,\mathrm{lat}}$. The three components are as follows.
    
    \begin{equation}
        t_{r,\mathrm{mem}} = \frac{D_r}{\eta\, B},
        \qquad
        t_{r,\mathrm{fp}} = \frac{F_r}{P_{64}},
        \qquad
        t_{r,\mathrm{lat}} = t_r - \max\left(t_{r,\mathrm{mem}},\, t_{r,\mathrm{fp}}\right) \geq 0.
        \label{eq:estimator-decomposition}
    \end{equation}
    
    \noindent The latency component covers the remaining kernel time, i.e., the time the kernel spends waiting. \citet{hong2009analytical} showed that this time arises mainly from waiting for memory accesses and at synchronisation points. Since the same loads and stores are issued irrespective of their precision, $t_{r,\mathrm{lat}}$ is assumed to remain unchanged under a change in precision. In contrast, $t_{r,\mathrm{mem}}$ and $t_{r,\mathrm{fp}}$ are rescaled for each strategy in Steps~4 and 5.

    \paragraph{\textbf{Step 3 - Traffic ratio}}\leavevmode\\
    The change in the DRAM traffic of each kernel is obtained from the arrays identified by the parser in Step~1. Only the arrays in code branches that execute for the case of interest are counted. Branches disabled by the input settings of the case (e.g., a viscous or shock-capturing switch) are skipped, since their arrays are never loaded. The traffic ratio of kernel $r$ under strategy $s$, relative to the FP64 build, is given as
    \begin{equation}
        \rho_{r,s} = \frac{\sum_{a\in\mathcal{A}_r} e_a\, w_a^{s}}{\sum_{a\in\mathcal{A}_r} e_a\, w_a^{64}}.
        \label{eq:rho}
    \end{equation}
    For the FP32 build, $w_a^{32} = 4$ for all floating-point arrays, while integer arrays retain their size. This gives $\rho_{r,32} \approx 0.5$. For AMP, $w_a^{\mathrm{AMP}} = 4$ only for the arrays declared in FP32, and $w_a^{\mathrm{AMP}} = w_a^{64}$ otherwise. Hence, $0.5 \leq \rho_{r,\mathrm{AMP}} \leq 1$. Each array is counted only once per kernel. This assumes that repeated stencil accesses to neighbouring points are served largely from the cache, so that they add little DRAM traffic.

    \paragraph{\textbf{Step 4 - Kernel time in AMP}}\leavevmode\\
    In AMP, the arithmetic is still performed in FP64. A precision conversion is hence required for every reference to an FP32 array within an FP64 expression, and for every store of an FP64 result into an FP32 array. The number of conversions per launch and the resulting conversion time are given by
    
    \begin{equation}
        N_{r,\mathrm{cvt}} = n_{r,\mathrm{it}} \sum_{a\in\mathcal{A}_r^{\mathrm{cvt}}} c_{r,a},
        \qquad
        t_{r,\mathrm{cvt}} = \frac{N_{r,\mathrm{cvt}}}{C},
        \label{eq:amp-cvt}
    \end{equation}
    
    \noindent where $C = n_{\mathrm{cvt}} N_{\mathrm{SM}} f_{\mathrm{clk}}$ is the conversion throughput of the accelerator. For the six GPU architectures considered for study, $n_{\mathrm{cvt}}$ is taken from the arithmetic instruction throughput table of the CUDA programming guide~\citep[Sec.~Arithmetic Instructions]{nvidia_cuda_guide}. Each conversion lies on the dependency chain between a load, the FP64 operation, and the store. It is hence assumed to add to the latency of the kernel rather than overlap with the DRAM transfers. The AMP kernel time is then calculated as
    \begin{equation}
        t_{r,\mathrm{AMP}} = \max\left(\rho_{r,\mathrm{AMP}}\, t_{r,\mathrm{mem}},\; t_{r,\mathrm{fp}}\right) + t_{r,\mathrm{lat}} + t_{r,\mathrm{cvt}}.
        \label{eq:amp-time}
    \end{equation}

    \paragraph{\textbf{Step 5 - Kernel time in SMP}}\leavevmode\\
    In SMP, the domain is split into an FP64 block and an FP32 block, each advanced by its own instance of the solver. The split is made once, before the estimate, from an FP64 flow field of the case of interest. As discussed in Section~\ref{sec:SMP}, grid points where $\log(\omega)$ exceeds an empirical threshold $\omega_{th}$ are assigned to the FP64 block, and the remaining points to the FP32 block. The work carried by each block is then described by the work fractions
    \begin{equation}
        \sigma_{p} =
        \begin{cases}
            N_{p}/N, & \text{kernels scaling with the number of points}, \\
            1, & \text{otherwise},
        \end{cases}
        \qquad p \in \{64,\, 32\},
        \label{eq:smp-split}
    \end{equation}
    where $N_{p}$ is the number of points in the FP64 or FP32 block, including its ghost cells, and $N$ is the number of points in the full domain. A kernel that loops over the grid points runs on each block separately, so each instance does only the share $\sigma_{64}$ or $\sigma_{32}$ of its work.
    
    The two instances are executed asynchronously on separate CUDA streams. Their DRAM traffic and arithmetic share the same memory system and execution units, and are hence additive. Their latency components, in contrast, can overlap only if both kernels are resident on the accelerator at the same time, as described in the CUDA programming guide~\citep[Sec.~``Concurrent Kernel Execution'']{nvidia_cuda_guide}. \citet{hong2009analytical} showed that the overlap of memory latency is limited by the number of threads that can be resident on the accelerator. The overlap condition is hence expressed through the resident thread capacity, $\Theta = n_{\mathrm{thr}} N_{\mathrm{SM}}$, as
    
    \begin{equation}
        t_{r,\mathrm{lat}}^{\mathrm{SMP}} =
        \begin{cases}
            \max(\sigma_{64},\sigma_{32})\; t_{r,\mathrm{lat}}, & n_{r,\mathrm{it}}\,(\sigma_{64} + \sigma_{32}) \leq \Theta,\\[2pt]
            (\sigma_{64} + \sigma_{32})\; t_{r,\mathrm{lat}}, & n_{r,\mathrm{it}}\,(\sigma_{64} + \sigma_{32}) > \Theta.
        \end{cases}
        \label{eq:smp-lat}
    \end{equation}
    
    The SMP kernel time is then calculated as
    
    \begin{equation}
        t_{r,\mathrm{SMP}} = \max\left((\sigma_{64} + \sigma_{32}\,\rho_{r,32})\, t_{r,\mathrm{mem}},\;
        \left(\sigma_{64} + \sigma_{32}\,\frac{P_{64}}{P_{32}}\right) t_{r,\mathrm{fp}}\right) + t_{r,\mathrm{lat}}^{\mathrm{SMP}}.
        \label{eq:smp-time}
    \end{equation}
    
    The two instances are synchronised once per iteration to exchange the ghost cells at their interface. This requires two device-wide barriers, whose cost is found to be negligible against the total kernel time of an iteration.

    \paragraph{\textbf{Step 6 - Time per iteration and speed-up}}\leavevmode\\
    The kernel times are summed over all kernels, weighted by their number of launches per time step. This gives the time per iteration of the FP64 build and of each strategy $s$, and the speed-up of each strategy $s$ over FP64, as follows.
    
    \begin{equation}
        T_{64} = \sum_r n_r\, t_r,
        \qquad
        T_{s} = \sum_r n_r\, t_{r,s},
        \qquad
        S_{s} = \frac{T_{64}}{T_{s}},
        \qquad s \in \{\mathrm{AMP},\, \mathrm{SMP}\}.
        \label{eq:speedup}
    \end{equation}
    
    \noindent In practice, a script reads the logs of the two profiling passes and evaluates Eqs.~\eqref{eq:estimator-decomposition} to \eqref{eq:speedup} for every kernel. The framework hence needs only a roofline profile of the solver on the target accelerator and a static analysis of its source code. It requires neither an implementation nor a run of either strategy. The framework is openly available at \url{https://github.com/Kartik2605/MP-Estimator-Tool}. Section~\ref{sec:results} tests the framework on a supersonic turbulent boundary layer case, against measured times on five GPUs from the A100 to the B200.
            
\section{Results}\label{sec:results}
 This section assesses the accuracy and computational performance of AMP and SMP on two configurations. For the NACA~0012 case (Section~\ref{sec:NACA}), the assessment examines whether AMP and SMP recover the features missed by FP32: the separation and reattachment of the boundary layer and the second-order statistics. The supersonic turbulent boundary layer then serves as an independent test case. On it, the accuracy and computational gains of AMP and SMP are assessed, and the measured speedups verify those predicted by the estimator before implementation.

    \subsection{Flow around a NACA 0012 wing section}\label{sec:NACA0012-accuracy}
    For the NACA 0012 case, the procedure of Section~\ref{sec:NACA} is followed. The flow is first advanced in FP64 for about 10 convective time units, by which point the Kelvin-Helmholtz instability has emerged. This state is adopted as the common initial condition for the AMP and SMP computations. Each computation is then advanced for about 2 convective time units to flush out the initial transients, and for a further 4 convective time units over which the mean statistics converge.

    \begin{figure}
        \centering
        \includegraphics[width=0.9\linewidth]{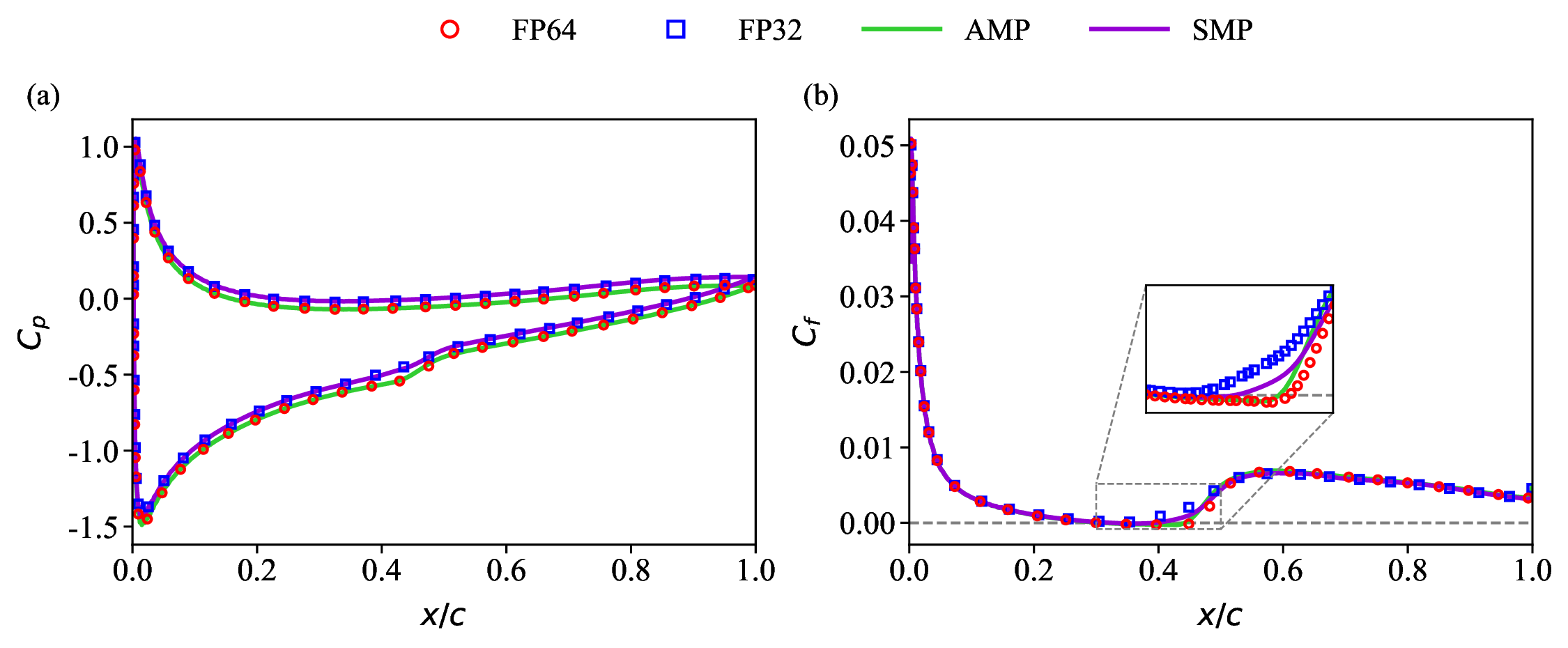}
        \caption{Time- and span-averaged (a) pressure coefficient, $C_p$, and (b) skin friction coefficient, $C_f$, along the NACA 0012 surface for the FP64, FP32, AMP, and SMP computations. AMP and SMP recover the FP64 $C_f$ in the separated region, which FP32 misses.}
        \label{fig:Cp-Cf-all}
    \end{figure}

    Fig.~\ref{fig:Cp-Cf-all} compares the time and span averaged distributions of $C_p$ and $C_f$ along the airfoil surface for the FP64, FP32, AMP, and SMP computations. Recall from Section~\ref{sec:NACA} that the FP32 distribution of $C_p$ deviates slightly from FP64 at $x/c \approx 0.3$ to $0.4$ on the suction surface of the airfoil. AMP reproduces the FP64 distribution of $C_p$, whereas the deviation is still observable with SMP. The skin friction coefficient discriminates more strongly between the computations. The flow remains attached in FP32, whereas FP64 predicts reversed flow at $x/c = 0.4$ and $0.5$. Both AMP and SMP capture this separation. AMP reproduces the FP64 distribution of $C_f$, while SMP improves on FP32.

    \begin{figure}
        \centering
        \includegraphics[width=0.8\linewidth]{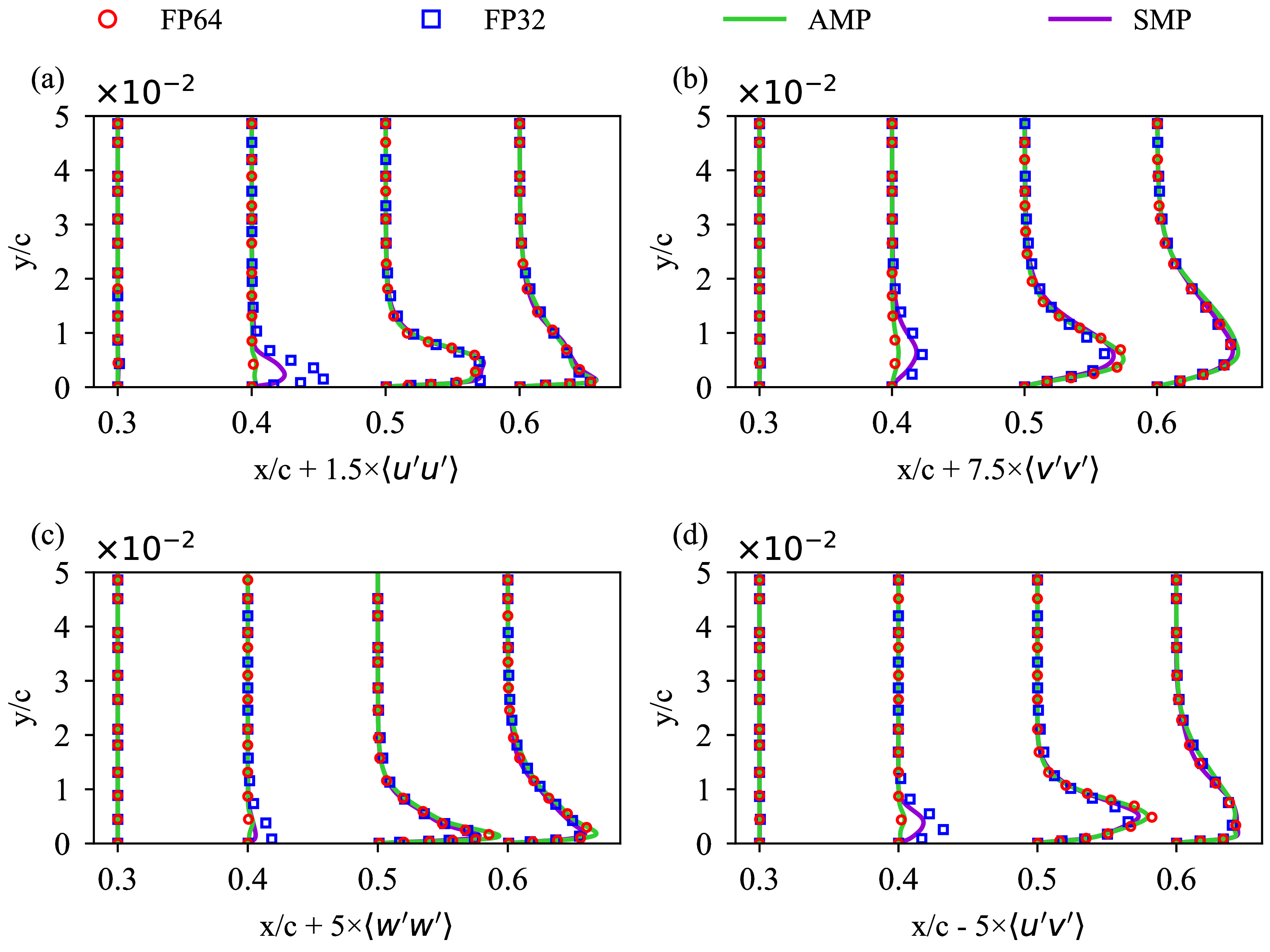}
        \caption{Resolved Reynolds stress profiles, (a) $\langle u'u'\rangle$, (b) $\langle v'v'\rangle$, (c) $\langle w'w'\rangle$, and (d) $\langle u'v'\rangle$, at $x/c = 0.3$, $0.4$, $0.5$, and $0.6$ on the NACA 0012 suction surface, offset by $x/c$ and scaled as indicated. AMP and SMP follow FP64 at all stations, whereas FP32 departs at $x/c = 0.4$.}
        \label{fig:reynolds-stresses-NACA}
    \end{figure}

    Fig. 15 compares the resolved Reynolds stress profiles at four streamwise stations on the suction surface (x/c = 0.3, 0.4, 0.5, and 0.6). The FP32 profiles depart markedly from FP64 at x/c = 0.4. This station lies in the separated shear layer upstream of reattachment, where the near-wall turbulent structures are least developed and unsteady vortical motions are active. The degradation of the FP32 stresses is hence consistent with the concentration of the sub-precision error in these regions. AMP reproduces the FP64 profiles at every station, including x/c = 0.4. SMP improves on FP32 but retains a deviation from FP64 at these stations. Retaining the sensitive arithmetic in FP64 is thus sufficient to preserve the second-order statistics, even where FP32 departs most from the reference. Retaining the sensitive regions in FP64 recovers a large part of them.

    \subsection{Supersonic turbulent boundary layer}\label{sec:FP-M1.3-case}
    The estimator and the mixed precision strategies are next tested on an entirely new configuration, a supersonic turbulent boundary layer at a free stream Mach number of $M_\infty = 1.3$. The Reynolds number based on the inlet momentum thickness and the freestream viscosity is $Re_{\theta} = 1181$. Unlike the airfoil configuration, this case is compressible and fully turbulent. It therefore tests whether the conclusions drawn so far carry over to a flow governed by compressibility effects. Before the mixed-precision strategies were implemented for this case, the estimator was applied to an Nsight Compute profile of the FP64 computation on each target accelerator. The speedup was estimated for each combination of the precision strategy and the implementations. The combinations with the best estimated gain were then carried forward to the present computations. The configuration of the case follows the earlier study of \citet{kumar2026assessment}, whose computational setup aligns with the numerical studies of \citet{olson2013directional}. The computational domain extends $L_x = 297\theta_{\mathrm{in}}$ in the streamwise direction, $L_{y} = 79.2\theta_{\mathrm{in}}$ in the wall normal direction, and $L_z = 63.4\theta_{\mathrm{in}}$ in the spanwise direction, where $\theta_{\mathrm{in}}$ is the momentum thickness of the inlet boundary layer. The flow is simulated on a grid of $N_x \times N_y \times N_z = 768 \times 256 \times 128$, comprising approximately 25.2 million grid points. The inner scale grid resolution is computed as $\Delta x^+ = u_{\tau}\Delta x / \nu_{w}$, where $u_{\tau}$ is the friction velocity and $\nu_{w}$ is the wall kinematic viscosity. The grid resolutions in inner wall units are $\Delta x^{+} = 12.7$, $\Delta y^{+}_{w} = 0.92$, and $\Delta z^{+} = 16.4$. A digital filter-based inflow turbulence technique \citep{xie2008efficient,touber2009large} is specified at the inflow boundary. Following \citet{veloudis2007novel}, the inflow plane is divided into two wall-normal regions to account for variations in turbulence length scales. Each region is assigned distinct integral length scales for the three velocity components ($u$, $v$, and $w$) based on the values reported by \citet{kumar2026assessment}. A no-slip, adiabatic wall condition is imposed on the bottom wall, while periodicity is enforced along the spanwise direction. The variables are extrapolated at the top and outlet boundaries. To minimise the influence of the outlet treatment, the computational domain is extended to $445\theta_{\mathrm{in}}$ in the streamwise direction. The nominal streamwise grid spacing is maintained up to $297\theta_{\mathrm{in}}$, beyond which the mesh is progressively coarsened toward the outlet. In addition, the mesh is gradually stretched toward the top boundary in the wall-normal direction to damp outgoing disturbances before they reach the domain boundaries. All four computations FP64, FP32, AMP, and SMP start from the same fully developed turbulent flow field. Each is advanced for $4$ convective time units, over which the flow statistics are accumulated.

\begin{figure}
        \centering
        \includegraphics[width=0.9\linewidth]{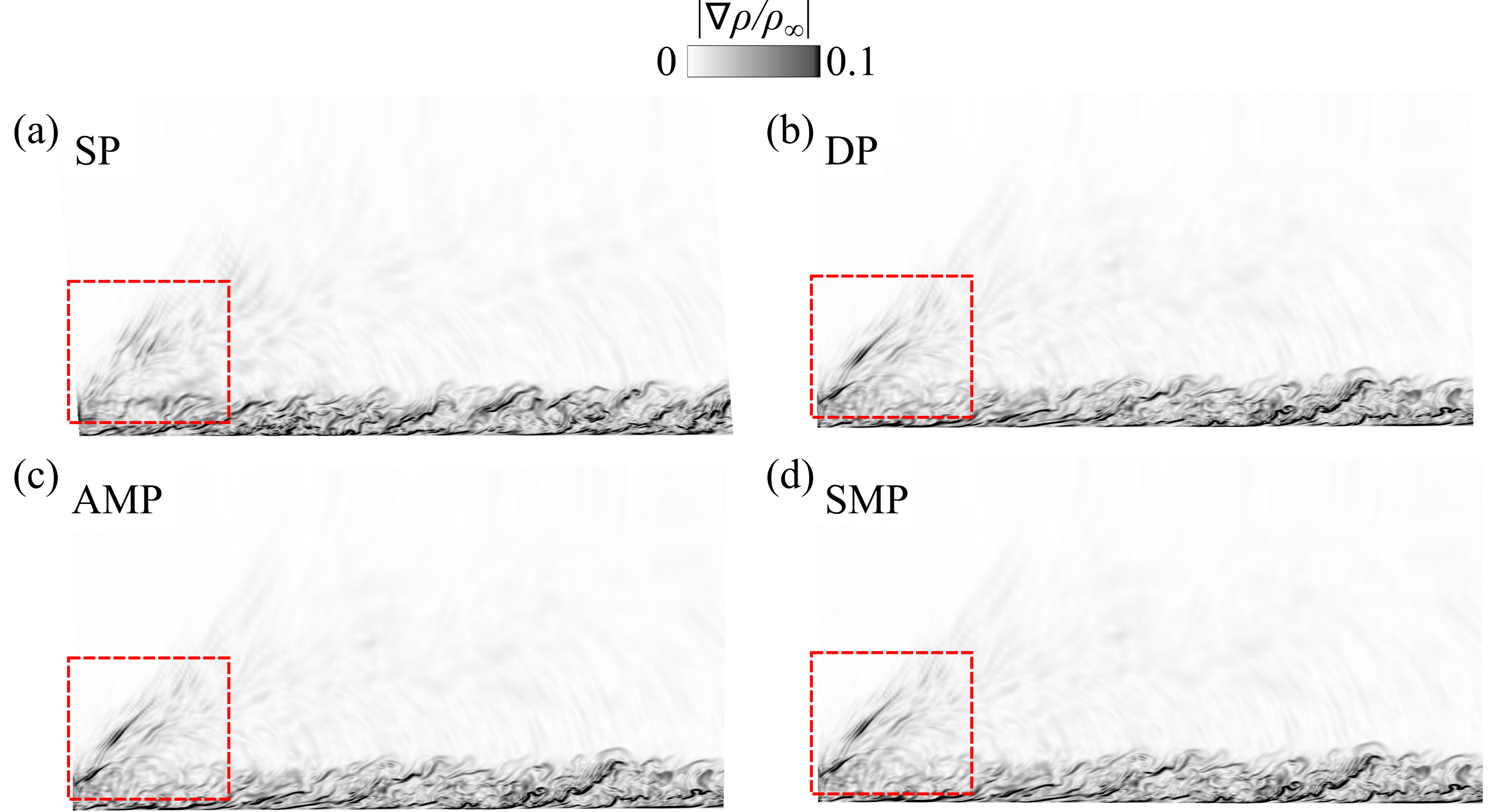}
        \caption{Instantaneous density gradient magnitude, $|\nabla \rho/\rho_\infty|$, in the $xy$ plane for the $M_\infty = 1.3$ turbulent boundary layer, computed with (a) FP32, (b) FP64, (c) AMP, and (d) SMP. The dashed boxes highlight the oblique wave emanating from the inlet, which FP32 resolves as fragmented striations rather than a single coherent structure.}
        \label{fig:M1.3-DGM-comparision}
    \end{figure}

    Fig.~\ref{fig:M1.3-DGM-comparision} compares the instantaneous density gradient magnitude, $|\nabla \rho/\rho_\infty|$, in the $xy$ plane for the four computations. In each case, a weak oblique wave emanates from the inlet, owing to the finite thickness of the inlet boundary layer. \citet{kumar2026assessment} reported the same feature. \citet{adler2018synthetic} noted that such spurious noise is produced by the non-equilibrium boundary layer over its early relaxation length, and is common to both recycling and synthetic turbulence generation. The FP64, AMP, and SMP computations capture this wave as a single sharp and coherent structure (dashed boxes). In the FP32 computation, in contrast, the same region shows a weaker and fragmented pattern of short striations. Further downstream, the AMP and SMP computations develop turbulent structures similar to those of FP64.

    Since direct measurements are not available in the supersonic regime, the skin friction is compared with incompressible correlations through the van Driest II transformation \citep{van1956problem},

    \begin{equation}
        C_{fi} = F_{c}\,C_{f},
        \qquad
        Re_{\theta i} = \frac{\mu_\infty}{\overline{\mu}_w}\,Re_{\theta} = Re_{\delta_2},
    \end{equation}

    \noindent where the subscript $i$ denotes the equivalent incompressible value, and $Re_{\delta_2}$ is the Reynolds number based on the momentum thickness and the wall viscosity. For an adiabatic wall,

    \begin{equation}
        F_{c} = \frac{\overline{T}_w/T_{\infty} - 1}{\arcsin^2 \alpha},
        \qquad
        \alpha = \sqrt{1-\frac{T_{\infty}}{\overline{T}_w}}.
    \end{equation}

    \begin{figure}[pos=!htbp]
        \centering
        \includegraphics[width=0.9\linewidth]{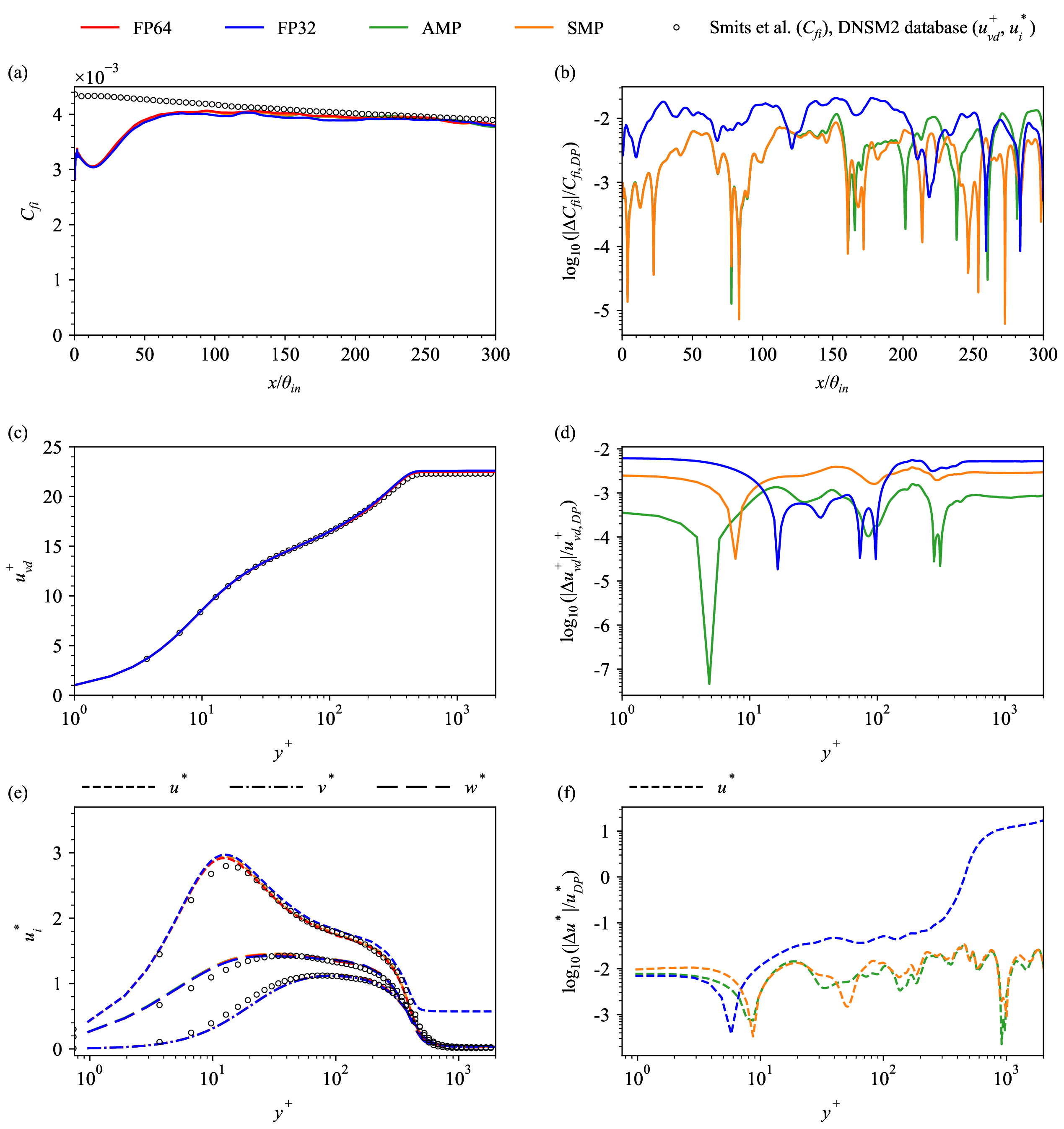}
        \caption{Statistics of the $M_\infty = 1.3$ turbulent boundary layer. Left: (a) skin friction coefficient, $C_{fi}$, (c) mean velocity, $u^+_{vd}$, and (e) velocity fluctuations, $u^*_i$, against reference data \citep{smits1983low,dnsm2} at $Re_{\delta_2} = 1327$. Right: (b), (d) and (f) show the relative difference from FP64, with (f) only for the streamwise component. FP32 departs from FP64 in $u^*$ towards the free stream, whereas AMP and SMP do not.}
        \label{fig:M1.3-Cf-uvd-comp}
    \end{figure}

    Fig.~\ref{fig:M1.3-Cf-uvd-comp}(a) compares $C_{fi}$ with the correlation of \citet{smits1983low}. All four computations deviate from the correlation in the recovery region downstream of the inlet. The inlet boundary layer requires an additional development length to reach a fully developed turbulent state, consistent with \citet{kumar2026assessment}. Beyond $x \approx 220\theta_{\mathrm{in}}$, the computed $C_{fi}$ approaches the correlation closely. The FP64, AMP, and SMP distributions are nearly indistinguishable over the entire domain. The FP32 distribution lies marginally below them between $x \approx 90\theta_{\mathrm{in}}$ and $200\theta_{\mathrm{in}}$. Fig.~\ref{fig:M1.3-Cf-uvd-comp}(c) compares $u^+_{vd}$ with the DNS profile at $Re_{\delta_2} = 1327$ and $Re_\tau = 447$ \citep{dnsm2,pirozzoli2011turbulence}. The four profiles collapse onto a single curve, and agree closely with the DNS across the viscous sublayer, the buffer layer, and the logarithmic region. All four slightly over-predict the wake region. Their difference from FP64 thus remains below about 0.6\%, and below about 0.2\% for AMP (Fig.~\ref{fig:M1.3-Cf-uvd-comp}(d)).

    Recall from Section~\ref{sec:characteristics} that the mean wall quantities are the least sensitive indicators of precision error. The second-order statistics provide a more stringent test. Fig.~\ref{fig:M1.3-Cf-uvd-comp}(e) compares the density-scaled velocity fluctuations with the DNS data \citep{dnsm2}. These are defined as $u^*_i = \sqrt{\overline{\rho}/\overline{\rho}_w}\,(\overline{u_i'^2})^{1/2}/u_{\tau}$. The spanwise and wall-normal components agree for all four computations. All four computations marginally depart from the DNS. They over-predict the near-wall peak at $y^+ \approx 12$ and the outer layer between $y^+ \approx 100$ and $300$. However, the streamwise component of FP32 differs significantly at the edge of the boundary layer. It does not decay to zero and instead levels off at a spurious $u^* \approx 0.57$ in the free stream beyond $y^+ \approx 500$. Its difference from FP64 increases sharply in this region, as shown in Fig.~\ref{fig:M1.3-Cf-uvd-comp}(f). In contrast, the AMP and SMP profiles overlap those of FP64 for all three components throughout the profile. Hence, FP32 corrupts the second-order statistics, whereas AMP and SMP recover them.

    \begin{table}[width=\linewidth,cols=7]
    \caption{Computational performance for the $M_\infty = 1.3$ turbulent boundary layer test case. The estimated time is predicted by the estimator (Section~\ref{sec:estimator}) before the computations, with its error relative to the measured time in parentheses. The energy accounts for the GPU board alone. The cost is based on median on-demand GPU rates \citep{amcompute2026}. The V100 is excluded, as its 32~GB of memory cannot hold the test case.}
    \label{table:M1.3-performance}
    \small
    \setlength{\tabcolsep}{4pt}
    \begin{tabular*}{\tblwidth}{@{\extracolsep{\fill}} llccccc @{}}
        \toprule
        Strategy & GPU
        & \begin{tabular}[c]{@{}c@{}}Estimated time\\ (ms) (error)\end{tabular}
        & \begin{tabular}[c]{@{}c@{}}Time per\\ iteration (ms)\end{tabular}
        & \begin{tabular}[c]{@{}c@{}}Runtime\\ memory (GB)\end{tabular}
        & \begin{tabular}[c]{@{}c@{}}Energy per\\ iteration (J)\end{tabular}
        & \begin{tabular}[c]{@{}c@{}}Cost per $10^6$\\ iterations (USD)\end{tabular} \\
        \midrule
        \multirow{5}{*}{FP64}
          & RTX 6000 Ada & $325$ $(3\%)$ & $336$ & $40.21$ & $94.84$ & $101.7$ \\
          & RTX PRO 6000 & $195$ $(1\%)$ & $196$ & $39.58$ & $71.21$ & $134.5$ \\
          & A100         & $245$ $(5\%)$ & $258$ & $40.19$ & $74.00$ & $136.9$ \\
          & H200         & $119$ $(3\%)$ & $123$ & $39.54$ & $58.31$ & $156.1$ \\
          & B200         & $96$  $(2\%)$ & $97$  & $39.65$ & $73.06$ & $215.3$ \\
        \midrule
        \multirow{5}{*}{AMP-GF-TF}
          & RTX 6000 Ada & $189$ $(7\%)$ & $176$ & $33.65$ & $29.04$ & $53.3$ \\
          & RTX PRO 6000 & $135$ $(8\%)$ & $125$ & $33.27$ & $42.75$ & $85.8$ \\
          & A100         & $166$ $(3\%)$ & $172$ & $33.64$ & $37.67$ & $91.3$ \\
          & H200         & $98$  $(2\%)$ & $99$  & $30.92$ & $37.34$ & $125.7$ \\
          & B200         & $79$  $(1\%)$ & $78$  & $31.03$ & $52.26$ & $173.1$ \\
        \midrule
        \multirow{5}{*}{SMP-TF}
          & RTX 6000 Ada & $180$ $(1\%)$ & $182$ & $36.28$ & $28.30$ & $55.1$ \\
          & RTX PRO 6000 & $123$ $(8\%)$ & $114$ & $34.66$ & $38.20$ & $78.2$ \\
          & A100         & $186$ $(1\%)$ & $185$ & $36.26$ & $40.15$ & $98.2$ \\
          & H200         & $109$ $(5\%)$ & $104$ & $34.63$ & $35.77$ & $132.0$ \\
          & B200         & $75$  $(1\%)$ & $76$  & $34.73$ & $42.89$ & $168.7$ \\
        \bottomrule
    \end{tabular*}
    \end{table}
    
    For the test case, the computational performance is measured on five of the six architectures considered in this study. The V100 card is excluded, since its 32~GB of VRAM memory cannot fit the test case. To measure the execution time and power drawn over the RK loop of Fig.~\ref{fig:quantities-sensitivity}, each strategy is first run for about $5000$ iterations on a single GPU, starting from the same developed initial flow field. The time per iteration, $t_{RK}$, is taken as the wall-clock time of the Runge-Kutta (RK) sub-loop, i.e., the four RK stages and the residual monitoring. It is recorded by timers in the solver at every iteration, after all GPU kernels have completed. The time-averaging of the flow statistics, the generation of the inflow turbulence, and the file input and output are excluded from measurement. The board power of the GPU, $P$, is sampled with \texttt{nvidia-smi}, along with the device memory consumption. The power drawn during the warm-up and shutdown of the GPU differs from that during the time stepping. Hence, sampling is started $2~s$ before and stopped $2~s$ after the solver, so that the record covers the whole run. These transients are then identified in the record. The samples within the wall-clock interval of the RK sub-loops are then averaged, excluding the identified transients. Both $t_{RK}$ and $P$ are then averaged over a window of $5000$ iterations, over which both quantities were found to vary little. The energy per iteration is then $E_{RK} = \bar{P}\,t_{RK}$, and it accounts for the GPU power board alone. The runtime memory is the peak device memory over the run. The cost per $10^6$ iterations is calculated as $10^6\,t_{RK}$ times the median on-demand GPU rate~\citep{amcompute2026}.

    \begin{figure}
        \centering
        \includegraphics[width=\linewidth]{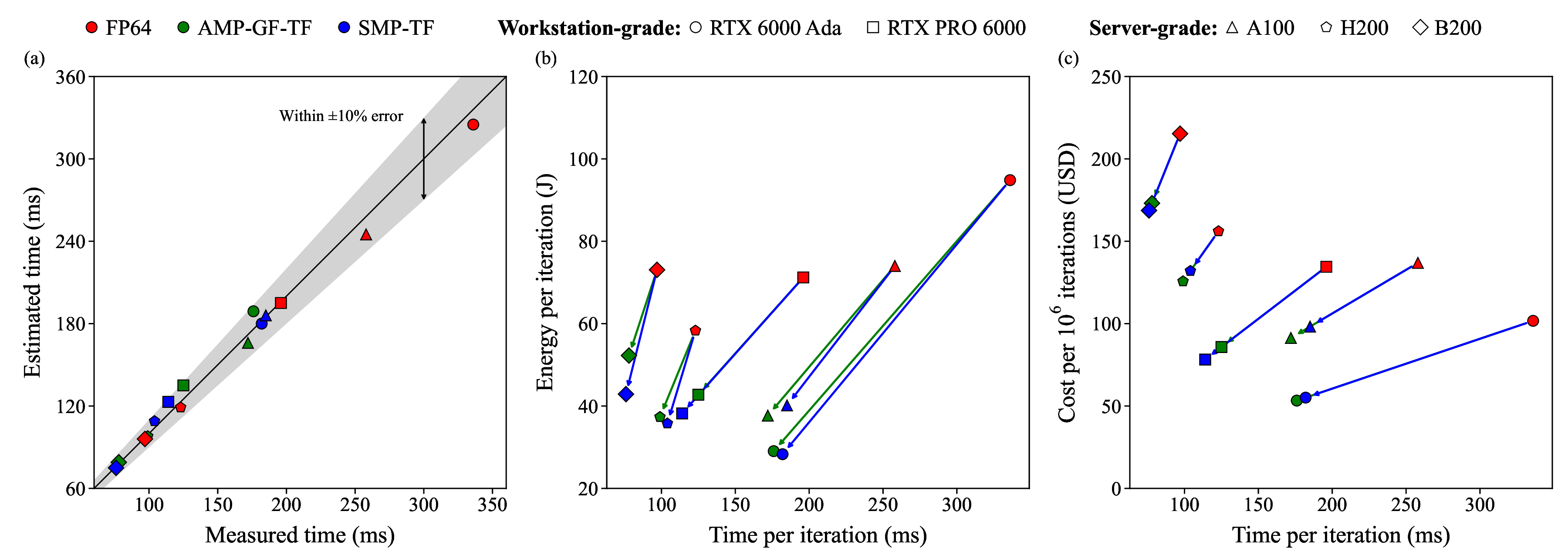}
        \caption{Computational gains for the $M_\infty = 1.3$ turbulent boundary layer. (a) Estimated against measured time, (b) energy, and (c) cost per $10^6$ iterations against time per iteration. Mixed precision lowers the time, energy, and cost on every GPU.}
        \label{fig:STBL-gains}
    \end{figure}

    Table~\ref{table:M1.3-performance} reports the times estimated by the proposed estimation framework alongside the measured values discussed before. TF is included in both strategies, since it reduces the data moved on all architectures. GF is included in AMP alone, since the roofline analysis of Section~\ref{sec:NACA0012-roofline-analysis} shows that it benefits the workstation architectures only when the filtering runs in FP32, whereas SMP retains most of the present domain in FP64. Across the server-grade architectures in FP64, the time per iteration falls from 258~ms on the A100 to 97~ms on the B200. However, the cost rises steeply from $137$ to $215$~USD per $10^6$ iterations, and the energy per iteration shows no systematic reduction. A newer architecture hence shortens the turnaround, but at a much higher cost, consistent with Fig.~\ref{fig:roofline-strategies}. Mixed precision offers a cheaper alternative by narrowing the gap between workstation-grade and server-grade architectures. In FP64, the RTX~6000~Ada takes $2.7$ times longer per iteration than the H200. With mixed precision, it takes only $1.4$ times longer, and it requires about 51\% less energy and 66\% lower cost. Similarly, the RTX~PRO~6000 in FP64 takes $2.0$ times longer per iteration than the B200. With mixed precision, it takes only $1.2$ times longer, with about 48\% less energy and 64\% lower cost.

    Fig.~\ref{fig:STBL-gains} shows three trends in these measurements. First, Fig.~\ref{fig:STBL-gains}(a) compares the time per iteration estimated by the proposed framework with the measured time. All estimates lie within 10\% of the measurements on every GPU. This demonstrates that the framework can predict the achievable speed-up reliably. Second, Fig.~\ref{fig:STBL-gains}(b) plots the energy per iteration against the time per iteration, with arrows from FP64 to each mixed-precision configuration on the same GPU. The speed-up is largest on the RTX~6000~Ada ($1.8$ to $1.9$) and smallest on the H200 and B200 ($1.2$ to $1.3$). This is consistent with the roofline analysis of Section~\ref{sec:NACA0012-roofline-analysis}, which shows that a reduction in precision shortens the runtime most where $\beta$ is high. The energy per iteration falls by $30-70\%$, a larger reduction than that seen in the time per iteration. This could be attributed to a lower mean power drawn for mixed precision, as less data is moved through the memory hierarchy, and the FP32 arithmetic of GF and SMP runs on the more energy-efficient FP32 cores. Third, Fig.~\ref{fig:STBL-gains}(c) plots the cost per $10^6$ iterations against the time per iteration. The server-grade GPUs occupy the shortest times, whereas the workstation GPUs with mixed precision occupy the lowest costs. With mixed precision, the workstation-grade GPUs thus become a competitive alternative to the server-grade GPUs, at about half the energy and a third of the cost. These figures are specific to the present solver, test case, and GPUs. Nonetheless, it shows that such gains are achievable, and that they are governed by $\beta$, by the formulation of the kernels, and by the native FP32 throughput. The proposed framework can thus evaluate these factors for any other combination of solver, problem, and GPU.

\section{Limitations}\label{sec:limitations}
The preceding sections showed that AMP and SMP recover the FP64 solution where FP32 fails. For the problems and GPUs considered here, they also deliver speed-ups of up to $1.9$ and energy savings on the workstation-grade GPUs. The proposed framework predicts these speed-ups within a 10\% error margin. This section outlines the limitations of these strategies, the framework, and the future work needed to generalise them. The only source of speed-up in AMP is the reduced volume of data moved, since the arrays stored in FP32 occupy half the bytes of their FP64 counterparts. Since every operation with mixed operands is promoted to FP64, the higher throughput of the FP32 cores is not exploited. The arithmetic intensity of the compute-bound kernels is thus not raised, and the precision conversions add a small latency to each kernel. In addition, the saving is bounded by the share of the memory held in the arrays that tolerate FP32 (about 14\% for the NACA 0012 case). This share is set by the solver and not by the problem, so the gain of AMP does not grow with the size or the complexity of the configuration. These two limitations motivate the SMP strategy, in which the FP32 region is executed natively on the FP32 cores, and the saving scales with the fraction of the domain assigned to FP32.

The SMP strategy assessed here is a proof of concept rather than an optimised implementation. Two limitations are worth recording. First, the partitioning is one-dimensional, i.e., applied only along the wall-normal direction. The vortical structures that set the FP64 region are not, in general, uniform along the streamwise and spanwise directions. Regions outside these structures in those directions are hence retained in FP64, and the fraction of the domain that could be assigned to FP32 is not fully realised. A three-dimensional partitioning would allow the FP64 region to track these structures more closely, at the cost of more complex block bookkeeping and ghost-cell exchange. Second, the threshold on $\log(\omega)$ is chosen empirically, guided by the accuracy of the resulting solution rather than by a formal criterion. A systematic characterisation of how this threshold governs the accuracy of SMP, and a pre-processing procedure that sets it automatically, are yet to be developed. Despite these limitations, the present implementation recovers the FP64 solution while reducing the runtime and the energy.

The estimation framework relies on kernel-level hardware performance counters collected with Nsight Compute. It therefore requires access to these counters on the target GPU, which, on shared clusters and cloud instances, is often restricted to administrators. In addition, the static analysis of Section~\ref{sec:estimator} must be implemented for each solver. For every kernel, it requires (a) the loop nest and its trip counts, (b) the set of distinct arrays referenced, with their sizes and precision under each strategy, (c) the number of references to each array converted between FP32 and FP64 in AMP, and (d) whether the work of the kernel scales with the number of grid points, for the work fractions of SMP. Apart from these inputs, the framework makes no assumption specific to the solver, the problem, or the architecture.

Despite these limitations, the present strategies recover the FP64 solution while reducing the runtime and the energy. This is of direct relevance to scale-resolving simulations of similar flows, such as the flow past airfoils and turbine blades~\citep{visbal2018analysis,tyacke2014large}, cavity flows~\citep{nampelly2022surface}, and boundary layers and shock interactions~\citep{touber2009large,pirozzoli2011turbulence}. Such simulations are typically memory bound and hence stand to benefit from reduced precision, provided it is applied selectively rather than uniformly. Future work will address the limitations outlined above to generalize SMP. This includes a three-dimensional partitioning, a systematic partitioning criterion, and an element-wise assignment of precision for unstructured solvers. The strategies and the estimator will also be assessed on more complex configurations, to establish how the gains of SMP grow with the fraction of the domain assigned to FP32.

\section{Conclusions}\label{sec:conclusion}
The present study assesses the use of reduced precision in large-eddy simulations of wall-bounded transitional and turbulent flows performed with a high-order finite-difference solver on GPUs. It is shown that such simulations can be performed at reduced precision without loss of accuracy, provided that the precision is reduced selectively. Two mixed-precision strategies (AMP and SMP) are developed on this basis, together with a framework that predicts their gains prior to implementation. The main findings are summarized below.

A uniform reduction to FP32 degrades the solution. Consistent with previous studies~\citep{siklosi2025reduced,karp2025effects}, FP32 preserves the statistics of the Taylor--Green vortex and the mean surface quantities of both wall-bounded configurations. For the transitional NACA~0012 airfoil, however, it corrupts the instantaneous solution and the second-order statistics, and fails to capture the separation and reattachment of the boundary layer. For the supersonic turbulent boundary layer at $M_\infty = 1.3$, its skin friction remains close to FP64, while its streamwise velocity fluctuations reach a spurious plateau of $u^* \approx 0.57$ in the free stream. Mean surface quantities alone are hence not a sufficient test of a reduced-precision computation. The instantaneous solution, the second-order statistics and the physics sensitive to small-scale motion must also be examined.

The sub-precision error is structured, and this structure determines where FP64 must be retained. The error originates in the accumulation in the time update and the cancellation in the derivative and metric evaluations. It concentrates in the unsteady regions of the flow, owing to phase errors between the FP32 and FP64 solutions that are largest where the flow varies rapidly. The question to be asked is therefore not whether, but where the precision can be reduced. In AMP, the sensitivity analysis guides the assignment of precision. Only the arrays identified as insensitive to reduced precision are stored in FP32, while the accumulation and cancellation stages are retained in FP64. In SMP, the local frequency guides the assignment of precision. The unsteady regions of high local frequency are retained in FP64, while the rest of the domain is computed natively in FP32. Both strategies recover the FP64 solution in the two configurations. In the supersonic boundary layer, they keep the skin friction within $1\%$ and the mean velocity within $0.6\%$ of FP64. This partly addresses the need noted by \citet{karp2025effects} for a measure of the effect of precision in different regions of the domain. Since the strategies rest on the error structure rather than on the solver, they should apply to other schemes with a similar error structure.

A kernel-level roofline analysis on six GPU architectures shows that the gain of mixed precision is governed by the extent to which the kernels utilize the available memory bandwidth, measured by $\beta$, rather than by the precision alone. On RTX~6000~Ada, where $\beta$ is highest, the time per iteration of the supersonic boundary layer falls from 336~ms to 176~ms, a speedup of $1.9$. On H200 and B200, where the kernels do not saturate the bandwidth, the speedup is only $1.2$ to $1.3$. Reformulating the kernels (GF and TF) is hence as important as the choice of precision. With this combined approach, the workstation-grade GPUs (RTX~6000~Ada and RTX~PRO~6000) reach on average about $75\%$ of the FP64 throughput of the server-grade GPUs (H200 and B200), at about $48\%$ less energy and $64\%$ lower cost per iteration. Precision should thus be treated as a design parameter of the simulation, chosen together with the numerical method and the hardware. The proposed framework supports this choice. It requires only a single FP64 roofline profile and a static analysis of the source code, and it predicts the time per iteration prior to implementation within $8\%$ of the measured value on all five GPUs.

The present study considers a single high-order finite-difference scheme on structured grids at moderate Reynolds numbers. Extensions to other discretizations, higher Reynolds numbers, complex geometries and hypersonic flows are required to establish the generality of the findings. Of the two strategies, SMP offers the potential for further gains. Its saving scales with the fraction of the domain assigned to FP32, rather than being bounded by the memory share of individual arrays. In the present structured solver, this fraction is limited by the one-dimensional partitioning. In unstructured solvers, the precision can instead be assigned element by element, so that the FP64 region tracks the unsteady flow closely. Generalizing SMP to unstructured grids is hence expected to realize its full potential. Its assessment on larger configurations, in which the unsteady regions occupy a smaller share of the domain, will establish how far its gains scale. Its scaling across multiple GPUs also remains to be assessed, and the framework needs validation on other solvers and architectures. Finally, the native use of FP16 and bfloat16, possibly with stochastic rounding, is a natural way forward.


\section*{Declaration of competing interest}
The authors declare that they have no known competing financial interests or personal relationships that could have appeared to influence the work reported in this paper.

\section*{Data availability}
Data will be made available on request.

\section*{Code availability}
{\def\UrlBreaks{\do\/\do-}%
The estimation framework of Section~\ref{sec:estimator} is available at \url{https://github.com/Kartik2605/MP-Estimator-Tool}. It consists of Python scripts that read two Nsight Compute logs for the FP64 solver, together with either a scan of its OpenACC Fortran source or a user-supplied kernel table for other languages, and return the estimated per-iteration times for AMP and SMP. The repository includes a step-by-step guide to profiling and configuration, and a synthetic three-stage Runge-Kutta example with its source code and roofline profile. \par}

\section*{Acknowledgments}
The authors thank the National PARAM Supercomputing Facility (NPSF) for providing computing resources in the PARAM Siddhi cluster under the National Supercomputing Mission (NSM). We also acknowledge NSM for providing access to the computing resources of `PARAM RUDRA' at P G Senapathy Centre, Play Field Ave, Indian Institute of Technology, Chennai, Tamil Nadu 600036, which is implemented by C-DAC and supported by the Ministry of Electronics and Information Technology (MeitY), and the Department of Science and Technology (DST), Government of India. The authors gratefully acknowledge access to the PARAM Rudra 20PF HPC System. We acknowledge the use of the computing resources of the AQUA cluster at the High Performance Computing Environment (HPCE), IIT Madras. The authors also thank Prof.~Rupesh Nasre (Department of Computer Science and Engineering, IIT Madras) for helpful discussions on GPU programming and on precision-related errors.

\section*{Declaration of generative AI and AI-assisted technologies in the manuscript preparation process}
During the preparation of this work the authors used Claude (Anthropic) to improve the grammar, language and readability of the manuscript text. After using this tool, the authors reviewed and edited the content as needed and take full responsibility for the content of the published article.



\bibliographystyle{unsrtnat}  

\bibliography{cas-refs}

@ARTICLE{karp2025effects,
  title={Effects of lower floating-point precision on scale-resolving numerical simulations of turbulence},
  author={Karp, Martin and Stanly, Ronith and Mukha, Timofey and Galimberti, Luca and Toosi, Siavash and Song, Hang and Dalcin, Lisandro and Rezaeiravesh, Saleh and Jansson, Niclas and Markidis, Stefano and others},
  journal={Journal of Computational Physics},
  pages={114600},
  year={2025},
  publisher={Elsevier}
}

@inproceedings{giangaspero2015case,
  title={Case c3. 3: Taylor-green vortex},
  author={Giangaspero, Giorgio and van der Weide, Edwin and Carpenter, MH and Mattsson, K},
  booktitle={Case Summary for 3rd Int. Workshop on Higher-Order CFD Methods},
  year={2015},
  organization={NASA}
}

@article{visbal2018analysis,
  title={Analysis of dynamic stall on a pitching airfoil using high-fidelity large-eddy simulations},
  author={Visbal, Miguel R and Garmann, Daniel J},
  journal={AIAA journal},
  volume={56},
  number={1},
  pages={46--63},
  year={2018},
  publisher={American Institute of Aeronautics and Astronautics}
}

@article{lorenz1969predictability,
  title={The predictability of a flow which possesses many scales of motion},
  author={Lorenz, Edward N},
  journal={Tellus},
  volume={21},
  number={3},
  pages={289--307},
  year={1969},
  publisher={Taylor \& Francis}
}

@article{boffetta2017chaos,
  title={Chaos and predictability of homogeneous-isotropic turbulence},
  author={Boffetta, Guido and Musacchio, Stefano},
  journal={Physical review letters},
  volume={119},
  number={5},
  pages={054102},
  year={2017},
  publisher={APS}
}

@article{wang2009spurious,
  title={A spurious evolution of turbulence originated from round-off error in pseudo-spectral simulation},
  author={Wang, Lian-Ping and Rosa, Bogdan},
  journal={Computers \& fluids},
  volume={38},
  number={10},
  pages={1943--1949},
  year={2009},
  publisher={Elsevier}
}

@article{vadlamani2018distributed,
  title={Distributed roughness effects on transitional and turbulent boundary layers},
  author={Vadlamani, Nagabhushana Rao and Tucker, Paul G and Durbin, Paul},
  journal={Flow, Turbulence and Combustion},
  volume={100},
  number={3},
  pages={627--649},
  year={2018},
  publisher={Springer}
}

@article{abdulgafoor2024entropy,
  title={Entropy damping and Bulk Viscosity based artificial compressibility methods on dynamically distorting grids},
  author={AbdulGafoor, CP and Rajananda, Aman and Shankar, Achu and Vadlamani, Nagabhushana Rao},
  journal={Computers \& Fluids},
  volume={279},
  pages={106328},
  year={2024},
  publisher={Elsevier}
}

@article{clausen2013entropically,
    title = {{Entropically damped form of artificial compressibility for explicit simulation of incompressible flow}},
    year = {2013},
    journal = {Physical Review E},
    author = {Clausen, Jonathan R},
    number = {1},
    month = {1},
    pages = {013309},
    volume = {87},
    publisher = {APS},
    url = {https://link.aps.org/doi/10.1103/PhysRevE.87.013309},
    doi = {10.1103/PhysRevE.87.013309},
    issn = {1539-3755}
}

@article{visbal2002use,
  title={On the use of higher-order finite-difference schemes on curvilinear and deforming meshes},
  author={Visbal, Miguel R and Gaitonde, Datta V},
  journal={Journal of Computational Physics},
  volume={181},
  number={1},
  pages={155--185},
  year={2002},
  publisher={Elsevier}
}

@article{visbal1999high,
  title={High-order-accurate methods for complex unsteady subsonic flows},
  author={Visbal, Miguel R and Gaitonde, Datta V},
  journal={AIAA journal},
  volume={37},
  number={10},
  pages={1231--1239},
  year={1999}
}

@article{dongarra2024hardware,
  title={Hardware trends impacting floating-point computations in scientific applications},
  author={Dongarra, Jack and Gunnels, John and Bayraktar, Harun and Haidar, Azzam and Ernst, Dan},
  journal={arXiv preprint arXiv:2411.12090},
  year={2024}
}

@article{https://doi.org/10.1029/2020MS002246,
author = {Klöwer, M. and Düben, P. D. and Palmer, T. N.},
title = {Number Formats, Error Mitigation, and Scope for 16-Bit Arithmetics in Weather and Climate Modeling Analyzed With a Shallow Water Model},
journal = {Journal of Advances in Modeling Earth Systems},
volume = {12},
number = {10},
pages = {e2020MS002246},
doi = {https://doi.org/10.1029/2020MS002246},
url = {https://agupubs.onlinelibrary.wiley.com/doi/abs/10.1029/2020MS002246},
eprint = {https://agupubs.onlinelibrary.wiley.com/doi/pdf/10.1029/2020MS002246},
note = {e2020MS002246 10.1029/2020MS002246},
year = {2020}
}

@article{williams2009roofline,
  title={Roofline: an insightful visual performance model for multicore architectures},
  author={Williams, Samuel and Waterman, Andrew and Patterson, David},
  journal={Communications of the ACM},
  volume={52},
  number={4},
  pages={65--76},
  year={2009},
  publisher={ACM, New York, NY, USA}
}

@article{haridas2022deep,
  title={Deep neural networks to correct sub-precision errors in CFD},
  author={Haridas, Akash and Vadlamani, Nagabhushana Rao and Minamoto, Yuki},
  journal={Applications in Energy and Combustion Science},
  volume={12},
  pages={100081},
  year={2022},
  publisher={Elsevier}
}

@article{siklosi2025reduced,
  title={Reduced and mixed precision turbulent flow simulations using explicit finite difference schemes},
  author={Sikl{\'o}si, B{\'a}lint and Sharma, Pushpender K and Lusher, David J and Reguly, Istv{\'a}n Z and Sandham, Neil D},
  journal={Future Generation Computer Systems},
  pages={108111},
  year={2025},
  publisher={Elsevier}
}

@article{xie2008efficient,
  title={Efficient generation of inflow conditions for large eddy simulation of street-scale flows},
  author={Xie, Zheng-Tong and Castro, Ian P},
  journal={Flow, turbulence and combustion},
  volume={81},
  number={3},
  pages={449--470},
  year={2008},
  publisher={Springer}
}

@article{veloudis2007novel,
  title={Novel implementation and assessment of a digital filter based approach for the generation of LES inlet conditions},
  author={Veloudis, I and Yang, Z and McGuirk, JJ and Page, GJ and Spencer, A},
  journal={Flow, Turbulence and Combustion},
  volume={79},
  number={1},
  pages={1--24},
  year={2007},
  publisher={Springer}
}

@article{touber2009large,
  title={Large-eddy simulation of low-frequency unsteadiness in a turbulent shock-induced separation bubble},
  author={Touber, Emile and Sandham, Neil D},
  journal={Theoretical and Computational Fluid Dynamics},
  volume={23},
  number={2},
  pages={79--107},
  year={2009},
  publisher={Springer}
}

@article{pirozzoli2011turbulence,
  title={Turbulence in supersonic boundary layers at moderate Reynolds number},
  author={Pirozzoli, Sergio and Bernardini, Matteo},
  journal={Journal of Fluid Mechanics},
  volume={688},
  pages={120--168},
  year={2011},
  publisher={Cambridge University Press}
}

@article{olson2013directional,
  title={Directional artificial fluid properties for compressible large-eddy simulation},
  author={Olson, Britton J and Lele, Sanjiva K},
  journal={Journal of Computational Physics},
  volume={246},
  pages={207--220},
  year={2013},
  publisher={Elsevier}
}

@misc{dnsm2,
  author = {{DNSM2 Database}},
  title = {{DNS} of Compressible Wall-Bounded Turbulence},
  year = {2026},
  howpublished = {\url{http://newton.dima.uniroma1.it/dnsm2/stat/}},
  note = {Accessed 27 January 2026}
}

@article{kumar2026assessment,
  title={Assessment of gradient-based reconstruction and artificial diffusivity methods in simulating high-speed compressible flows},
  author={Kumar, Ritu Raj and Saini, Shivam and Vadlamani, Nagabhushana Rao and Chamarthi, Amareshwara Sainadh},
  journal={Computers \& Fluids},
  volume={320},
  pages={107275},
  year={2026},
  doi={10.1016/j.compfluid.2026.107275}
}

@article{adler2018synthetic,
  title={Synthetic generation of equilibrium boundary layer turbulence from modeled statistics},
  author={Adler, Michael C and Gonzalez, David R and Stack, Cory M and Gaitonde, Datta V},
  journal={Computers \& Fluids},
  volume={165},
  pages={127--143},
  year={2018}
}

@article{van1956problem,
  title={The problem of aerodynamic heating},
  author={Van Driest, E Reginald},
  journal={Aeronautical Engineering Review},
  volume={15},
  number={10},
  pages={26--41},
  year={1956}
}

@article{smits1983low,
  title={Low-{R}eynolds-number turbulent boundary layers in zero and favorable pressure gradients},
  author={Smits, A J and Matheson, N and Joubert, P N},
  journal={Journal of Ship Research},
  volume={27},
  number={3},
  pages={147--157},
  year={1983}
}

@inproceedings{hatfield_accelerating_2019,
	address = {New York, NY, USA},
	series = {{PASC} '19},
	title = {Accelerating {High}-{Resolution} {Weather} {Models} with {Deep}-{Learning} {Hardware}},
	isbn = {978-1-4503-6770-7},
	url = {https://dl.acm.org/doi/10.1145/3324989.3325711},
	doi = {10.1145/3324989.3325711},
	urldate = {2026-11-01},
	booktitle = {Proceedings of the {Platform} for {Advanced} {Scientific} {Computing} {Conference}},
	publisher = {Association for Computing Machinery},
	author = {Hatfield, Sam and Chantry, Matthew and Düben, Peter and Palmer, Tim},
	month = jun,
	year = {2019},
	pages = {1--11},
}

@article{brogi2024floating,
  title={On floating point precision in computational fluid dynamics using OpenFOAM},
  author={Brogi, Federico and Bn{\`a}, Simone and Boga, Gabriele and Amati, Giorgio and Ongaro, T Esposti and Cerminara, Matteo},
  journal={Future Generation Computer Systems},
  volume={152},
  pages={1--16},
  year={2024},
  publisher={Elsevier}
}

@article{homann2007impact,
  title={Impact of the floating-point precision and interpolation scheme on the results of DNS of turbulence by pseudo-spectral codes},
  author={Homann, Holger and Dreher, J{\"u}rgen and Grauer, Rainer},
  journal={Computer Physics Communications},
  volume={177},
  number={7},
  pages={560--565},
  year={2007},
  publisher={Elsevier}
}

@article{marot2025mixed,
  title={Mixed-precision in high-order methods: the impact of floating-point precision on the ADER-DG algorithm},
  author={Marot-Lassauzaie, Marc and Bader, Michael},
  journal={arXiv preprint arXiv:2504.06889},
  year={2025}
}

@article{kahan1965pracniques,
  title={Pracniques: further remarks on reducing truncation errors},
  author={Kahan, William},
  journal={Communications of the ACM},
  volume={8},
  number={1},
  pages={40},
  year={1965},
  publisher={ACM, New York, NY, USA}
}

@article{mohan2017scaling,
  title={Scaling of Lyapunov exponents in homogeneous isotropic turbulence},
  author={Mohan, Prakash and Fitzsimmons, Nicholas and Moser, Robert D},
  journal={Physical Review Fluids},
  volume={2},
  number={11},
  pages={114606},
  year={2017},
  publisher={APS}
}

@article{higham1993accuracy,
  title={The accuracy of floating point summation},
  author={Higham, Nicholas J},
  journal={SIAM Journal on Scientific Computing},
  volume={14},
  number={4},
  pages={783--799},
  year={1993},
  publisher={SIAM}
}

@article{goldberg1991every,
  title={What every computer scientist should know about floating-point arithmetic},
  author={Goldberg, David},
  journal={ACM computing surveys (CSUR)},
  volume={23},
  number={1},
  pages={5--48},
  year={1991},
  publisher={ACM, New York, NY, USA}
}

@article{benz2012dynamic,
  title={A dynamic program analysis to find floating-point accuracy problems},
  author={Benz, Florian and Hildebrandt, Andreas and Hack, Sebastian},
  journal={ACM SIGPLAN Notices},
  volume={47},
  number={6},
  pages={453--462},
  year={2012},
  publisher={ACM, New York, NY, USA}
}

@book{higham_accuracy_2002,
	edition = {Second},
	title = {Accuracy and {Stability} of {Numerical} {Algorithms}: {Second} {Edition}},
	isbn = {978-0-89871-521-7 978-0-89871-802-7},
	shorttitle = {Accuracy and {Stability} of {Numerical} {Algorithms}},
	url = {https://epubs.siam.org/doi/book/10.1137/1.9780898718027},
	doi = {10.1137/1.9780898718027},
	language = {en},
	urldate = {2026-11-02},
	publisher = {Society for Industrial and Applied Mathematics},
	author = {Higham, Nicholas J.},
	month = jan,
	year = {2002},
}

@article{jammy2019performance,
  title={Performance evaluation of explicit finite difference algorithms with varying amounts of computational and memory intensity},
  author={Jammy, Satya P and Jacobs, Christian T and Sandham, Neil D},
  journal={Journal of Computational Science},
  volume={36},
  pages={100565},
  year={2019},
  publisher={Elsevier}
}

@inproceedings{hong2009analytical,
  title={An analytical model for a GPU architecture with memory-level and thread-level parallelism awareness},
  author={Hong, Sunpyo and Kim, Hyesoon},
  booktitle={Proceedings of the 36th annual international symposium on Computer architecture},
  pages={152--163},
  year={2009}
}

@article{yang2020hierarchical,
  title={Hierarchical Roofline analysis for GPUs: Accelerating performance optimization for the NERSC-9 Perlmutter system},
  author={Yang, Charlene and Kurth, Thorsten and Williams, Samuel},
  journal={Concurrency and Computation: Practice and Experience},
  volume={32},
  number={20},
  pages={e5547},
  year={2020},
  publisher={Wiley Online Library}
}

@manual{nvidia_cuda_guide,
  title        = {{CUDA C++ Programming Guide}},
  author       = {{NVIDIA Corporation}},
  organization = {NVIDIA Corporation},
  note         = {Version 12.x. Available at \url{https://docs.nvidia.com/cuda/cuda-c-programming-guide/}, accessed November 2026},
  year         = {2025}
}

@article{tutkun2012gpu,
  title={A GPU application for high-order compact finite difference scheme},
  author={Tutkun, Bulent and Edis, Firat Oguz},
  journal={Computers \& Fluids},
  volume={55},
  pages={29--35},
  year={2012},
  publisher={Elsevier}
}

@article{demko1984decay,
  title={Decay rates for inverses of band matrices},
  author={Demko, Stephen and Moss, William F and Smith, Philip W},
  journal={Mathematics of computation},
  volume={43},
  number={168},
  pages={491--499},
  year={1984}
}

@article{zhang2010fast,
  title={Fast tridiagonal solvers on the GPU},
  author={Zhang, Yao and Cohen, Jonathan and Owens, John D},
  journal={ACM Sigplan Notices},
  volume={45},
  number={5},
  pages={127--136},
  year={2010},
  publisher={ACM, New York, NY, USA}
}

@misc{amcompute2026,
  author       = {{American Compute}},
  title        = {{GPU} cloud price comparison: on-demand prices per {GPU}-hour},
  year         = {2026},
  howpublished = {\url{https://www.amcompute.com/gpu-cloud-prices}},
  note         = {Median on-demand rates per GPU-hour: RTX 6000 Ada \$1.09, RTX PRO 6000 \$2.47, A100 80GB \$1.91, H200 \$4.57, B200 \$7.99; updated 1 December 2026; accessed 21 December 2026}
}

@inproceedings{lo2014roofline,
  title={Roofline model toolkit: A practical tool for architectural and program analysis},
  author={Lo, Yu Jung and Williams, Samuel and Van Straalen, Brian and Ligocki, Terry J and Cordery, Matthew J and Wright, Nicholas J and Hall, Mary W and Oliker, Leonid},
  booktitle={International Workshop on Performance Modeling, Benchmarking and Simulation of High Performance Computer Systems},
  pages={129--148},
  year={2014},
  organization={Springer}
}

@article{Brandvik2010An,
title={An Accelerated 3D Navier–Stokes Solver for Flows in Turbomachines},
author={Tobias Brandvik and Graham Pullan},
journal={Journal of Turbomachinery},
year={2010},
volume={133},
pages={021025},
doi={10.1115/1.4001192}
}

@article{van2017microhh,
  title={MicroHH 1.0: A computational fluid dynamics code for direct numerical simulation and large-eddy simulation of atmospheric boundary layer flows},
  author={Van Heerwaarden, Chiel C and Van Stratum, Bart JH and Heus, Thijs and Gibbs, Jeremy A and Fedorovich, Evgeni and Mellado, Juan Pedro},
  journal={Geoscientific Model Development},
  volume={10},
  number={8},
  pages={3145--3165},
  year={2017},
  publisher={Copernicus Publications, G{\"o}ttingen, Germany}
}

@article{goc2021large,
  title={Large eddy simulation of aircraft at affordable cost: a milestone in computational fluid dynamics},
  author={Goc, Konrad A and Lehmkuhl, Oriol and Park, George Ilhwan and Bose, Sanjeeb T and Moin, Parviz},
  journal={Flow},
  volume={1},
  pages={E14},
  year={2021},
  publisher={Cambridge University Press}
}

@article{higham2019squeezing,
  title={Squeezing a matrix into half precision, with an application to solving linear systems},
  author={Higham, Nicholas J and Pranesh, Srikara and Zounon, Mawussi},
  journal={SIAM journal on scientific computing},
  volume={41},
  number={4},
  pages={A2536--A2551},
  year={2019},
  publisher={SIAM}
}

@article{nampelly2022surface,
  title={Surface roughness effects on cavity flows},
  author={Nampelly, Ganesh and Malathi, Ananth Sivaramakrishnan and Vaid, Aditya and Vadlamani, Nagabhushana Rao and Rengarajan, Sriram and Kontis, Konstantinos},
  journal={Flow, Turbulence and Combustion},
  volume={109},
  number={4},
  pages={1215--1239},
  year={2022},
  publisher={Springer}
}

@article{tyacke2014large,
  title={Large eddy simulation for turbines: methodologies, cost and future outlooks},
  author={Tyacke, James and Tucker, Paul and Jefferson-Loveday, Richard and Rao Vadlamani, Nagabushana and Watson, Robert and Naqavi, Iftekhar and Yang, Xiaoyu},
  journal={Journal of Turbomachinery},
  volume={136},
  number={6},
  pages={061009},
  year={2014},
  publisher={American Society of Mechanical Engineers}
}

\end{document}